%% file: main.tex
\documentclass{article}
\usepackage{array,microtype,graphicx,booktabs,enumitem,amsmath,amssymb,amsthm}
\usepackage{xcolor}
\usepackage[hyperfootnotes=false]{hyperref}
\usepackage{latexml}
\iflatexml
\usepackage{authblk,natbib}
\title{Last-Iterate Convergence with Optimal Regret from Action Counts Alone}
\author[1,2]{Yilin Cheng}
\author[3]{Jie Sun}
\author[4]{Bichuan Feng}
\affil[1]{Fudan University, Shanghai, China}
\affil[2]{Zhongguancun Academy, Beijing, China}
\affil[3]{University of Science and Technology of China, Hefei, China}
\affil[4]{Nankai University, Tianjin, China}
\date{}
\else
\usepackage[preprint]{preprint2026}
\icmltitlerunning{Last-Iterate Convergence with Optimal Regret from Action Counts Alone}
\fi
\hypersetup{pdftitle={Last-Iterate Convergence with Optimal Regret from Action Counts Alone},pdfauthor={Yilin Cheng, Jie Sun, Bichuan Feng},pdfsubject={Preprint}}
\newtheorem{theorem}{Theorem}
\newtheorem{lemma}[theorem]{Lemma}
\newtheorem{corollary}[theorem]{Corollary}

\newcommand{\E}{\mathbb{E}} \newcommand{\Prb}{\mathbb{P}}
 \newcommand{\Z}{\mathbb Z}
\DeclareMathOperator{\dist}{dist}\DeclareMathOperator{\sgn}{sgn}\DeclareMathOperator{\clip}{clip}
\DeclareMathOperator{\TV}{TV}
\begin{document}
\iflatexml
\maketitle
\else
\twocolumn[
\icmltitle{Last-Iterate Convergence with Optimal Regret from Action Counts Alone}
\begin{icmlauthorlist}
\icmlauthor{Yilin Cheng}{fudan,zgc}
\icmlauthor{Jie Sun}{ustc}
\icmlauthor{Bichuan Feng}{nankai}
\end{icmlauthorlist}
\icmlaffiliation{fudan}{Fudan University, Shanghai, China}
\icmlaffiliation{zgc}{Zhongguancun Academy, Beijing, China}
\icmlaffiliation{ustc}{University of Science and Technology of China, Hefei, China}
\icmlaffiliation{nankai}{Nankai University, Tianjin, China}
\icmlkeywords{online learning, learning in games, last-iterate convergence, external regret, matching pennies}
\vskip 0.3in
]
\printAffiliationsAndNotice{}
\fi
\begin{abstract}
Two players can converge almost surely to a mixed equilibrium in their current strategies while guaranteeing $O(\sqrt T)$ regret against every opposing action sequence, even when each observes only the date and the opponent's cumulative action count. This disproves a conjecture of Muthukumar, Phade and Sahai. For every fixed competitive two-action game, we determine the sharp almost-sure rate of convergence. A pair of jointly designed count tables attains $O(t^{-1/8}\sqrt{\log\log t})$, even with bounded count errors fixed before play. With exact counts, every pair of deterministic count tables with square-root regret incurs deviations of at least this order infinitely often almost surely. Each player sees an imbalance that only the other can correct. In matching pennies, four rounds of simultaneous play turn the sign of that imbalance into a drift in the count visible to the other player. A periodic response reads the signal at low regret cost. The converse shows how regret limits the variation of the responses across counts and hence the strength of this signal. Lean~4 proofs accompany the counterexample and both rate bounds.
\end{abstract}

\section{Introduction}
In matching pennies, tossing a fair coin on every round keeps a player's current strategy at equilibrium. Against an opponent who always plays the same action, this costs linear regret. Standard no-regret dynamics such as multiplicative weights face the opposite problem. Their current strategies can cycle around or move away from the mixed equilibrium \citep{bailey2018multiplicative,mertikopoulos2018cycles,vlatakis2020mixed}.

\citet[Conjecture~1, p.~2814]{muthukumar2025impossibility} (MPS) asked whether this tension is inevitable for players who respond only to the date and the opponent's empirical frequency. Each player knows the opponent's count of ones but sees neither the order of those actions nor its own count.
\par\smallskip\noindent{\itshape Can two players who observe only the date and the opposing count guarantee $O(\sqrt T)$ regret on every opposing sequence and still converge almost surely to equilibrium?}\par\smallskip\noindent
MPS proved impossibility for responses monotone in the frequency and conjectured that the restriction could be dropped. We show that the answer changes when monotonicity is removed. For every fixed competitive binary game, the best almost-sure rate under this regret constraint is $t^{-1/8}\sqrt{\log\log t}$ (Table~\ref{tab:scope}).

\begin{table*}[t]
\centering\small
\caption{Summary of results for a fixed competitive binary game under $O(\sqrt T)$ regret on every opposing sequence and horizon. The error $d_t$ is defined in \eqref{eq:dt}. Offsets are fixed before play. The rate bounds and the convergence in Theorem~\ref{t:learn} hold almost surely.}\label{tab:scope}
\renewcommand{\arraystretch}{1.14}
\setlength{\tabcolsep}{0pt}
\begin{tabular*}{\textwidth}{@{\extracolsep{\fill}}lllll@{}}
\toprule
Result & Observations & Response Class & Self-Play Conclusion & Where Proved \\
\midrule
\citet{muthukumar2025impossibility} & Exact counts & Monotone in count & $\Prb(d_t\to0)<1$ & Prior impossibility \\
Theorem~\ref{t:learn} & Exact counts & Deterministic count tables & $d_t\to 0$ ($C_G=448$ in matching pennies) & Secs.~\ref{sec:packet}--\ref{sec:speed}, App.~\ref{app:elementary-proof} \\
Theorem~\ref{th:speed} (upper) & Bounded offsets & Multiscale waves & $d_t=O(t^{-1/8}\sqrt{\log\log t})$ & Sec.~\ref{sec:speed}, Apps.~\ref{app:biased}--\ref{app:pulses} \\
Theorem~\ref{th:speed} (lower) & Exact counts & Every pair of count tables & $\limsup t^{1/8}d_t/\sqrt{\log\log t}>0$ & Sec.~\ref{sec:speed}, Apps.~\ref{app:sensitivity}--\ref{app:eighth} \\
Corollary~\ref{cor:jointvariation} & Exact counts & $\mathcal V_j\not\to\infty$ & $\Prb(d_t\to0)=0$ & Sec.~\ref{sec:discussion}, App.~\ref{app:eighth} \\
\bottomrule
\end{tabular*}
\end{table*}

\paragraph{Who sees the error, and who can fix it?}
The column player sees whether the row player has played too many ones. Only the row player can correct that imbalance. To tell the row player which way to move, the column player must send a signal through its own count, which it cannot see. Four rounds of simultaneous play create a small drift in that count whose direction depends on the sign of the row imbalance. Repetition makes the signal readable. The challenge is to pay for both transmission and correction on every opposing sequence.
\begin{itemize}[leftmargin=*,itemsep=1.5pt,topsep=3pt,parsep=0pt]
\item \emph{How can players communicate through counts?} A fourth-order term in the law of four simultaneous rounds moves the column count in a direction set by the row imbalance (Section~\ref{sec:packet}).
\item \emph{Why is the communication affordable?} The row reads the column count through a periodic response. Its bounded primitive reduces the regret cost of a read of $\ell$ draws with bias $a$ from $O(\ell a)$ to $O(ad+\ell a/d)$ (Section~\ref{sec:transfer}).
\item \emph{Why does convergence persist?} Wordwise regret also forces the counts into the central region, and a coupling keeps them there (Section~\ref{sec:transfer}).
\item \emph{Why can't convergence be faster?} The product of the two responses' differences across counts creates the signal, and wordwise regret limits that product (Section~\ref{sec:speed}).
\end{itemize}

\paragraph{Relation to existing work.}
Results on learning in games differ in what players observe, what they remember, whether the game is known, which regret is guaranteed and which notion of convergence is proved. Uncoupled and completely uncoupled dynamics restrict what players know about one another's payoffs and actions \citep{hart2003uncoupled,hart2006stochastic,babichenko2012completely}, and regret testing reaches equilibrium under severe information restrictions \citep{foster2006regret,germano2007testing}. Fictitious play and its smoothed variants respond to empirical frequencies \citep{fudenberg1998theory}; stochastic fictitious play converges globally in zero-sum games, but to a perturbed equilibrium \citep{hofbauer2002stochastic}. Optimistic methods that forget the past slowly, such as optimistic multiplicative weights, can keep a constant duality gap for arbitrarily many rounds in some $2\times2$ games \citep{cai2024forgetful}, while optimistic and perturbed updates converge in the last iterate when they receive gradient feedback or keep additional state \citep{daskalakis2019last,wei2021linear,hsieh21a,abe24}.

With bandit feedback in unknown zero-sum games, uncoupled learners attain last-iterate rates for the duality gap of order $t^{-1/8}$ \citep{cai2023uncoupled} and the optimal high-probability exponent $1/4$ up to logarithmic factors \citep{fiegel2025harder,fiegel2026optimal}. Observing opposing actions permits $1/2$ \citep{hait2026near,zhang2026minimax}. Those learners keep internal state and the game is unknown. Here the game is known, but the response at each date must be identical on every permutation of the opposing sequence, regret is imposed on every such sequence, and we study almost-sure deviations of the declarations. The exponent $1/8$ in Theorem~\ref{th:speed} reflects this information structure and should not be ranked against those rates. \citet{tsuchiya25a} charge cumulative deviations from recommended play; in our robust construction the players follow their declarations, a sensor may distort the running count on every date, and the budget bounds the largest error in a single report.

\section{Model and the First Result}\label{sec:model}
The players take actions $I_s,J_s\in\{0,1\}$. Centered matching pennies has payoffs $r(i,j)=(i-1/2)(j-1/2)$ and $-r(i,j)$. A competitive binary game has strictly opposing best-response cycles and an interior equilibrium $(p,q)$. Relabel the actions so that the row's payoff difference between actions one and zero increases in the column action $j$. This difference vanishes in expectation at $q$, so it is $\alpha(j-q)$ with $\alpha>0$, and by the opposing best responses the column difference is $-\beta(i-p)$ with $\beta>0$. Subtracting terms that depend only on the opposing action and dividing by $\alpha,\beta$ gives $(i-p)(j-q)$ and $-(i-p)(j-q)$, which preserves the regret exponent.

\paragraph{Information.} We call $t$ the state date after $t$ actions. Write $X_t=\sum_{s\le t} I_s$ and $Y_t=\sum_{s\le t}J_s$. With $\mathcal F_t$ their joint history, the two actions at date $t+1$ are conditionally independent Bernoulli draws with parameters $P_{t+1}=F_t(Y_t)$ and $Q_{t+1}=G_t(X_t)$. Each function is deterministic and may be designed using both payoff matrices of the fixed game. During play its only inputs are the date and the opposing count. The joint history $\mathcal F_t$ serves the analysis only.

\paragraph{Regret and convergence.} The regret of a player uses the payoff of its declared mixture against the realized opposing action. The comparator is the best fixed pure action in hindsight. Write $R_1(T),R_2(T)$ for these regrets in the normalized payoffs. On an opposing sequence (word) $j_{1:T}$, writing $y_T=\sum_{s=1}^T(j_s-q)$, we require
\[
\begin{aligned}
 R_1(T)&=\max_{i\in\{0,1\}}(i-p)y_T\\
 &\quad-\sum_{s=1}^T(P_s-p)(j_s-q)\le C_G\sqrt T .
\end{aligned}
\]
For the column, maximize $-(j-q)x_T$ over $j\in\{0,1\}$ and subtract $-\sum_{s=1}^T(Q_s-q)(i_s-p)$, where $x_T=\sum_{s=1}^T(i_s-p)$. The bound must hold for every word and every horizon. It is a deterministic statement, so we may substitute a realized opposing sequence path by path. Convergence, in contrast, is a statement about self-play. We measure the current declarations by
\begin{equation}\label{eq:dt}
 d_t=\max(|P_{t+1}-p|,|Q_{t+1}-q|).
\end{equation}

\begin{theorem}[Learning from counts]\label{t:learn}
For each fixed competitive binary game there are two jointly designed deterministic count tables with declared-mixture regret $R_i(T)\le C_G\sqrt T$ on every opposing word and horizon. Their declarations converge to $(p,q)$ almost surely after every prescribed finite history. For the construction in centered matching pennies one may take $C_G=448$.
\end{theorem}

A prescribed prefix initializes the counts and the clock. From that date on the players use fresh independent private uniforms, which defines a continuation even for a prefix that the rules would never have generated. The regret bound applies to a player following its rule from the first round and does not charge it for decisions imposed externally.

\paragraph{Why this resolves the conjecture.}
For $t\ge1$ define the response to empirical frequency $j/t$ by $f_{t+1}(j/t)=F_t(j)$, and similarly for the column. Interpolation between grid points gives maps on the entire unit interval. Thus the policies are mean-based in MPS Definition~3. The words in the regret bound can be chosen separately at each $T$, as required by Definition~2. In matching pennies changing the payoff to the indicator of a match multiplies regret by two and preserves the exponent. Appendix~\ref{sec:mps-guide} records the exact conventions.

\paragraph{Square-root regret is the optimal order.} Against independent fair bits, every predictable declaration earns zero in expectation. The fixed comparator earns $|S_T|/4$ for the sum $S_T$ of $T$ independent fair signs. Since $\E S_T^2=T$ and $\E S_T^4\le3T^2$, H\"older gives $\E|S_T|\ge\sqrt{T/3}$. Independent equilibrium draws give the same order with game-dependent constants in the general case.

\paragraph{Scope.} Both players know the game and agree on roles and a calendar. The conjecture permits this (Appendix~\ref{sec:mps-guide}), but our tables form a jointly designed protocol, not an algorithm that each player could run against an unknown opponent. We allow a different table at every date, but two histories with the same date and opposing count must induce identical declarations. We prove Theorem~\ref{t:learn} first for matching pennies, which already refutes the conjecture. Section~\ref{sec:speed} handles unequal probabilities and count errors.

\section{How Four Draws Transmit a Sign}\label{sec:packet}
Let $x_t=X_t-t/2$ and $y_t=Y_t-t/2$. To correct the row, call $U=X$ the \emph{target} and $Z=Y$ the \emph{register}. The column generates the register and sees the target. The row generates the target and sees the register. Interchange these roles to correct the column. Write $w=U-t/2$, $z=Z-t/2$, and $S=\sgn_+(w)$ with ties positive.

\begin{table}[t]
\centering\small
\caption{One packet: biases from $1/2$, of size $a$. The register generator reads only the target count $U$, and the target player reads only the register count $Z$. The square wave $h=\pm1$ of period $d$ gives the position of the register and first enters on draw three. The sign $S$ of the target first enters on draw four.}\label{tab:four-round}
\renewcommand{\arraystretch}{1.12}
\setlength{\tabcolsep}{9pt}
\begin{tabular}{@{}ccc@{}}
\toprule Draw & Register bias & Target bias \\ \midrule
1 & $0$ & $0$\\
2 & $a(-1)^U$ & $a(-1)^Z$\\
3 & $0$ & $ah(z)(-1)^Z$\\
4 & $aS(-1)^U$ & $0$\\ \bottomrule
\end{tabular}
\end{table}

To steer the register toward a grid that encodes $S$, one needs both $S$ and the position of the register relative to the grid. The register generator knows $S$ but not the position. The target player knows the position but not $S$. The packet below multiplies the two pieces of information through the parities of the counts, which each player can read from the other's count.

For a period $d$ divisible by four let $h(z)$ equal $+1$ on $z\bmod d\in[0,d/2]$ and $-1$ elsewhere. Table~\ref{tab:four-round} gives the biases from $1/2$ used in the central region. A \emph{packet} consists of four rounds. In each round both players draw simultaneously. The date specifies the draw number. Each count in the table is evaluated immediately before that draw.

\subsection{The Fourth-Order Term}
\begin{figure}[t]
\centering
\includegraphics[width=.99\linewidth]{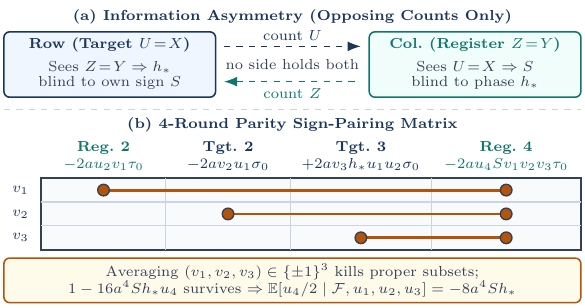}
\caption{Information asymmetry and sign pairing behind \eqref{eq:fourlaw} when correcting the row count. (a) Each player sees only the opposing count, so neither holds both $S$ and $h_*$. (b) Each target sign $v_i$ appears once in draws 2--3 and again in draw~4; averaging leaves $1-16a^4 S h_* u_4$, so $\E[u_4/2\mid\mathcal F,u_1,u_2,u_3]=-8a^4 S h_*$.}\label{fig:sign-pairing}
\end{figure}

For this calculation alone, use the table everywhere and fix $S$ at the packet opening. Write $u_i,v_i\in\{\pm1\}$ for twice the centered register and target increments. Relative to eight independent fair signs, a draw of sign $u$ with bias $\delta$ contributes $1+2\delta u$ to the likelihood. A raw count parity changes by the factor $-u$. Thus with opening parities $\sigma_0=(-1)^Z,\tau_0=(-1)^U$ and $h_*=h(z+(u_1+u_2)/2)$, the likelihood is
\[
\begin{aligned}
 &(1-2au_2v_1\tau_0)(1-2av_2u_1\sigma_0)\\
 &\quad{}\times(1+2av_3h_*u_1u_2\sigma_0)(1-2au_4S v_1v_2v_3\tau_0).
\end{aligned}
\]
Fix the register path and average over the target signs. Each $v_i$ for $i\le3$ occurs once among the first three nonconstant terms and again in the last term (Figure~\ref{fig:sign-pairing}). Every proper nonempty selection has an unpaired sign and averages to zero. The product of all four nonconstant parts leaves $-16a^4 S h_*u_4$. Conditional on the opening history,
\begin{equation}\label{eq:fourlaw}
 \Prb(u_1,u_2,u_3,u_4\mid\mathcal F)
       =\frac{1-16a^4S h_*u_4}{16}.
\end{equation}
The factor $S$ comes from the register generator and $h_*$ from the target player. Their product appears only because the target signs that carry $h_*$ also change the parity read on draw four.

\subsection{From a Sign to a Displacement}
In this marginal law, given the opening history alone, the first three register increments are independent fair half-steps. Conditioning on the full history inside the packet need not preserve fairness. Given $u_1,u_2,u_3$, the fourth centered increment $u_4/2$ has mean $-8a^4S h(z_2)$, where $z_i$ is the register position after draw $i$. For $S=+1$ this pushes toward $d\Z$ and for $S=-1$ toward $d(\Z+1/2)$. There is a subtlety. The third draw can carry the register across a midpoint after the direction has been set.

Let $r$ be the opening distance to the desired grid. If $r>4$ the path stays between the same neighboring grid points, with midpoint $m$. Write $e_i=z_i-m$. Distance is $d/2-|e_i|$. At draw two, $g=-S h(z_2)$ is a subgradient of $|e_2|$, also when $e_2=0$. Hence
\[
 \E[|e_4|\mid\mathcal F,u_1,u_2]\ge |e_2|+8a^4.
\]
The two fair draws give $\E[|e_2|\mid\mathcal F]\ge |e_0|$. Thus the expected decrease in distance is at least $8a^4$ even with a midpoint crossing.

For $a\le1/8$ put $\lambda=a^4$. The distance changes by at most two. Taylor expansion outside $r\le4$ gives a factor at most $1-8a^8+2e^{2\lambda}a^8\le1-5a^8$ in its exponential moment. Inside, $e^{6\lambda}<2$. With $r'$ the next distance,
\begin{equation}\label{eq:coreB}
 \E[e^{\lambda r'}\mid\mathcal F]\le(1-5a^8)e^{\lambda r}+2.
\end{equation}
Iterate over a \emph{preparation} of $p_n$ packets with the same fixed sign. Using $r_0\le d/2$ and Markov's inequality at the end gives, uniformly over the preparation history $\mathcal G$ at its start, $\Prb(r_{p_n}>d/32\mid\mathcal G)\le\pi_n$ with
\begin{equation}\label{eq:coreC}
 \pi_n=e^{-a^4d/32}\!\left(e^{-5a^8p_n+a^4d/2}+\frac{2}{5a^8}\right)\!.
\end{equation}
After these packets the target reads $z$ with bias $-ab(z)$ for $L$ draws, where $b(z)=1-4\dist(z,d\Z)/d$. The register uses zero bias. If the row has too many ones ($S=+1$), the preparation drives the register near $d\Z$ with probability at least $1-\pi_n$; there $b=1$, and the row lowers its probability of one. If $S=-1$, it similarly ends near $d(\Z+1/2)$, where $b=-1$, and the row raises it. Whenever the register is within $d/16$ of the selected grid, $Sb(z)\ge3/4$.

\section{From the Packet to Actual Play}\label{sec:transfer}
Three gaps separate the packet from a proof. The packet uses a frozen sign, whereas the actual register generator re-evaluates $S$ from the current count on each fourth draw. A packet costs regret on arbitrary words. And the protocol operates only near balanced counts. We first fix the schedule and pay for it on arbitrary words, then compare actual cycles with the frozen calculation in self-play, and finally show that the counts enter the central region and stay there.

\begin{figure}[t]
\centering
\includegraphics[width=.99\linewidth]{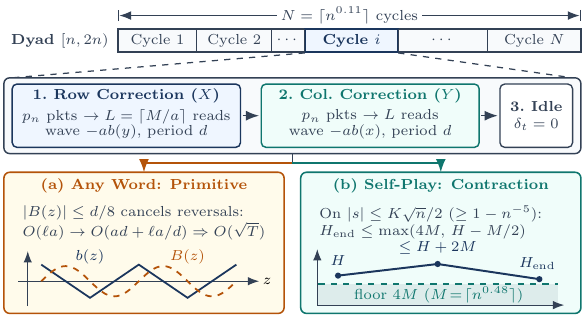}
\caption{One cycle and its two guarantees. Along any word, the reads are charged through a bounded primitive (Lemma~\ref{lem:wordwise}). In self-play, with probability at least $1-n^{-5}$, a cycle that stays inside the cutoff takes the radius $H$ of the counts to at most $\max(4M,H-M/2)$ (Lemma~\ref{lem:real-cycle}). Lemma~\ref{lem:entry-chain} makes this control permanent.}\label{fig:clock}
\end{figure}

\subsection{The Response at an Arbitrary Date}
In Figure~\ref{fig:clock}, $M$ sets the correction size. It must dominate cycle noise yet fit inside a square-root window. The first draw is fair. Call a doubling block $[n,2n)$ of state dates a \emph{dyad}, with $n=2^j$. Set
\[
\begin{aligned}
 a&=\min(1/8,n^{-0.01}),& p_n&=\lceil n^{0.35}\rceil,\\
 M&=\lceil n^{0.48}\rceil,& N&=\lceil n^{0.11}\rceil,\quad L=\lceil M/a\rceil .
\end{aligned}
\]
Round $n^{0.30}$ to the nearest positive multiple $d$ of four, breaking ties upward. Divide the dyad at $n+\lfloor in/N\rfloor$, $0\le i\le N$. Each of the $N$ cycles first corrects $X$, then $Y$. Each correction consists of $p_n$ packets followed by $L$ read draws. Write $\delta_t$ for the bias from these rules, using the current sign on draw four. Set $\delta_t=0$ for the remainder of the cycle, or throughout the dyad if $n^{0.30}<2$ or the two corrections do not fit the shortest cycle.

A large opposing imbalance must trigger a response even if the other player ignores the protocol. Let $s$ be the opposing centered count, and let $\sigma=1$ for the row and $-1$ for the column. Use width $K=1$ except when $30\mid j$, when we widen to $K=256$. We call the start of such a block a widening. Define
\[
\begin{aligned}
 V(s)&=\max_{|v|\le1/2}\{vs-K\sqrt n\,|v|-\sqrt n\,v^2/2\},\\
 \chi(s)&=\max\{0,\min\{1,2-2|s|/(K\sqrt n)\}\}.
\end{aligned}
\]
The actual probability of one is
\begin{equation}\label{eq:elementary-policy}
 \frac{1}{2}+\sigma V'(s)+\chi(s)\delta_t(s).
\end{equation}
We also write $V_{n,K},\chi_{n,K}$ to show the scale. Whenever $\chi>0$, the baseline derivative vanishes. Hence the probability is legal, and the packet and read rules apply without modification on $|s|\le K\sqrt n/2$. The date fixes every phase. No player stores a sign or observes the other player's declaration.

\subsection{Why the Reads Are Affordable}
The best fixed action earns $A(s)=|s|/2$ cumulatively. Denote a centered opposing step by $\Delta s=\pm1/2$. The baseline earns $V'(s)\Delta s$ in either orientation. Since $V'$ is $1/\sqrt n$-Lipschitz and
$0\le A-V\le(K/2+1/8)\sqrt n$, telescoping Taylor's bound on any dyad fragment leaves at most $(K/2+1/4)\sqrt n$ of the comparator increment unpaid.

There are at most $4Np_n$ biased packet draws per player, costing at most $2Np_na$. The long reads need a different argument. Bounding them by their length would cost order $NLa\asymp n^{0.59}$, too large for optimal regret. Instead, the mean-zero triangular wave $b$ has a periodic primitive bounded by $d/8$. Integration by parts, using the total variation two of $\chi$, bounds the integral of $f=a\chi b$ over any interval by $ad/2$ in absolute value. Taylor's bound for a primitive of $f$ now gives on any read fragment of $\ell$ draws
\[
 \left|\sum f(s)\Delta s\right|
 \le \frac{ad}{2}+\frac{\ell a}{2d}+\frac{\ell a}{4K\sqrt n}.
\]
This holds even if the count reverses direction at every step. Along any path the sum stays close to the change of a bounded primitive, so what an opponent gains while the count moves one way it returns when the count moves back, up to the range of the primitive and Taylor terms of order $\ell a/d$. Summing over at most $N$ reads and adding the packet cost gives $O(n^{0.45})$. Comparator increments telescope across dyads. Their square-root costs sum geometrically, giving $O(\sqrt T)$ even at a horizon inside a read. Lemma~\ref{lem:wordwise} tracks rounding and gives the stated constant.

\subsection{When the Sign Can Be Frozen}
At a reachable tie the actual mean register displacement over one packet is $1/16$, whereas freezing the sign gives $-1/512$ (Appendix~\ref{app:elementary-proof}). The two drifts have opposite signs, so we cannot condition on a sign that persists without changing the path law. Instead we control how far the target can move before making any use of the signal.

Start at an arbitrary actual cycle opening $\tau$. Use the same fresh private uniforms to run an \emph{unrestricted} copy, with probabilities $1/2+\delta_t$ everywhere and signs still evaluated at the current counts. For each of its two preparations, also start a frozen copy at that preparation's own opening counts. Fix its sign to the target's sign at $\tau$, which is measurable with respect to the history at the start of the preparation. Equation~\eqref{eq:coreC} applies conditionally to each copy, including the second one after the first read.

\paragraph{One event for the whole cycle.}
Require both frozen preparations to end within $d/32$ of their grids. In the unrestricted run, require the two coordinate noise maxima over all cycle prefixes to be at most $B=0.249n^{0.48}$, and the register noise maximum on each read to be at most $d/32$. Noise is the sum of sampled bits minus their conditional means. For $C_n=\lceil n/N\rceil$, maximal Hoeffding and a union bound give conditional failure at most
\[
 2\pi_n+4e^{-2B^2/C_n}+4e^{-2(d/32)^2/L}.
\]
Writing $f\gg g$ when $f/g\to\infty$, our choices give $a^8p_n\gg a^4d\gg\log n$ and $B^2/C_n,\,d^2/L\gg\log n$. Thus the failure probability is eventually at most $n^{-5}$; Appendix~\ref{sec:elementary-scales} verifies this from $n_*=2^{180}$ even with the cap on $a$.

\paragraph{Displacement before localization.}
For either coordinate the total absolute predictable displacement in the two preparations is at most $4p_na$. Only its own target read contributes another $aL\le M+a$. On the event above, every prefix therefore has displacement at most $M+e_n$, where $e_n=4p_na+a+B\le M/4$.
We have fixed the event before testing sign persistence. A target starting within $2M$ ends within $4M$ without using any signal. A more distant target keeps its sign throughout the cycle. Its unrestricted and frozen preparations then agree by induction on the common uniforms. Its register stays within $d/16$ of the correct grid during the read, so its absolute imbalance falls by at least $3aL/4-4p_na-B\ge M/2$.

Write $H_t=\max(|x_t|,|y_t|)$. With $H=H_\tau$, this proves the two unrestricted bounds
\begin{equation}\label{eq:main-cycle}
 H_{\rm peak}\le H+2M,\quad H_{\rm end}\le\max(4M,H-M/2).
\end{equation}
When the peak fits inside $K\sqrt n/2$, the actual and unrestricted paths agree at every draw by \eqref{eq:elementary-policy}. We now show why this eventually happens permanently.

\subsection{Entering the Region and Staying There}
The regret calculation is also an entry argument. Put $u_t=P_{t+1}-1/2$, $v_t=Q_{t+1}-1/2$, and let $W_n$ be the sum of the two declared gains; on every pair of words, $\frac{1}{2}(|x_n|+|y_n|)=R_1(n)+R_2(n)+W_n$. In self-play $\Delta W=u_t\Delta y-v_t\Delta x$ has conditional mean $u_tv_t-v_tu_t=0$ and absolute value at most $1/2$. Small regret therefore keeps the centered counts of order $\sqrt n$ whenever $W_n=O(\sqrt n)$. At a widening opening $n$, the previous widening was a factor $2^{30}$ earlier. The baseline cost per player divided by $\sqrt n$ is at most
\[
 \frac{3}{4}(\sqrt2+1)+\frac{255}{2(2^{15}-1)}<1.82
\]
apart from the first draw. All earlier program charges sum to $O(n^{0.45})$. Thus eventually $R_i(n)\le6\sqrt n$, and $W_n\le20\sqrt n$ implies $H_n\le64\sqrt n$.

For $k$ consecutive widening dates $n_i$, the sum of $W_{n_i}/\sqrt{n_i}$ weights increment $h$ by $c_h=\sum_{i:n_i\ge h}n_i^{-1/2}$. Overlap is harmless because
\[
 \sum_h c_h^2=\sum_{i,j=1}^k 2^{-15|i-j|}<1.001k .
\]
By orthogonality the sum has second moment $O(k)$, while missing every test requires a sum above $20k$. Its probability tends to zero from every deterministic starting index. Intersecting over those indices gives arbitrarily late successful openings almost surely. After a prescribed prefix ending at $s$, start the tests after $s$. The extra deterministic term $W_s\sum_i n_i^{-1/2}$ stays bounded in $k$ by geometric spacing. Corollary~\ref{cor:tail} starts the process directly at the prescribed counts.

The sum of the cycle failure probabilities is finite since $\sum_{n=2^j\ge n_*}Nn^{-5}<\infty$. By Borel--Cantelli, choose along each successful path a widening after the last failure with $H_n\le64\sqrt n$. This choice is made path by path; it is not a stopping time, and no conditional probability is evaluated at it. By \eqref{eq:main-cycle} all peaks fit below $128\sqrt n$ and $NM/2\ge80\sqrt n$ (the margin over $64\sqrt n$ also covers prescribed starts) brings the radius below or equal to $4M$ by the end of the dyad. At the next dyad $M$ can only increase and every peak fits the ordinary cutoff since $6M<\sqrt n/2$ at each later scale. Induction gives permanent agreement. The deviations are now bounded by $a\to0$, proving the matching-pennies case of Theorem~\ref{t:learn}.

\input{speed-main}

\section{What the Results Rule Out}\label{sec:discussion}
\paragraph{Smoothness restores impossibility.}
Fix $n=2^j$ and $m=\lceil L_0\sqrt n\rceil$ as in Corollary~\ref{cor:jointvariation}. For each response at $n\le t<2n$, take $m$ consecutive counts starting at $\lfloor\theta t\rfloor-\lfloor m/2\rfloor$, with $\theta=q$ for the row and $p$ for the column. Sum the fourth powers of the $m-1$ internal jumps, divide by $m$ and take the fourth root. Let $b_t$ be the smaller of the two values. Even positive probability of convergence requires $\mathcal V_j=\sum_{n\le t<2n}b_t^2\to\infty$. If at each late date one response changes by $O(t^{-1/2})$ per count, then $\mathcal V_j=O(1)$. Convergence thus fails almost surely even if the smoother player changes at every date.

\paragraph{A few exceptional counts do not suffice.}
In \eqref{eq:elementary-policy} suppress the signals. On the first $\lfloor n^{3/4}\rfloor$ dates of each late dyad add $n^{-1/4}$ to both baselines only at opposing count $\lfloor t/2\rfloor$. This costs $O(\sqrt n)$ per dyad. The squared maximum jumps sum to at least order $n^{1/4}$. But each spike affects just two edges among $\Theta(\sqrt n)$, contributing $O(n^{-3/4})$ to the squared fourth mean. Baseline jumps are $O(n^{-1/2})$. Thus $\mathcal V_j=O(1)$ in Corollary~\ref{cor:jointvariation}, ruling out convergence.

\paragraph{Where independence fails.}
MPS reduce their conjecture to a lower bound on the mass of individual central counts. Our players concentrate their counts in a band narrower than the diffusive scale, although every late draw is nearly fair. MPS Definition~7 (p.~2815) compares the actual column count $Y_t$ with a sum $Z_t^*$ of independent bits having the same one-round marginals. For the elementary rule from date zero,
\[
 \TV(\mathcal L(Y_t),\mathcal L(Z_t^*))\ge1-O(t^{-1/50}).
\]
Indeed, with probability at least $1-t^{-4}$ Corollary~\ref{cor:tail} places $Y_t$ within $6\lceil t^{0.48}\rceil$ of $t/2$. The independent sum has maximal atom $O(t^{-1/2})$, so its mass there is $O(t^{-1/50})$. To see the atom bound, $\E Q_s\to1/2$ by bounded convergence. Thus all late characteristic factors have modulus at most $e^{-c u^2}$ for $|u|\le\pi$, and Fourier inversion gives the claim.

In particular $\E Z_t^*=\E Y_t=t/2+O(t^{0.48})$ and $\operatorname{Var} Z_t^*\le t/4$, so a band of radius $2\sqrt t$ around $t/2$ has independent mass bounded below even after removing the smaller interval, while the actual mass left there is at most $t^{-4}$. The minimum actual-to-independent mass ratio in that band is thus $O(t^{-4})$, violating MPS Definition~7, (33), the hypothesis of their Theorem~5. The optimal pair also gives total variation tending to one (Appendix~\ref{app:separation}).

\paragraph{Failure after a prefix.}
A conditional reduction \citep[Definition~4.1 and Theorem~4.4]{partial137} assumes a local binomial lower bound after a finite history. Our example violates this hypothesis after every history of positive probability. Fix any finite history $h$ of positive probability under the elementary matching-pennies pair, and let $A_t$ be the integer counts with $6\lceil t^{0.48}\rceil<|z-t/2|\le 2\sqrt t$. Once $t\ge T_h$ is large enough that the length of $h$ is at most $t^{4/9}$, Corollary~\ref{cor:tail} with $T=t$ gives $\Prb(Y_t\in A_t\mid h)\le t^{-4}$, whereas $\Prb(\operatorname{Bin}(t,1/2)\in A_t)\ge 15/16-O(t^{-1/50})$ by Chebyshev's inequality and the largest binomial atom. The ratio therefore tends to zero on these sets.

\paragraph{Onset and scope.}
The elementary rule can signal at $4096$, but its uniform estimates start at $2^{180}$. Even at $t=2^{301}$ the bound $(2/t)^{1/100}$ is $1/8$. For the rate-optimal construction, the enable test rules out signaling on all dyads with $n\le10^{289}$ (Appendix~\ref{app:pulsetransfer}). Both constructions require coordinated roles, a known game and a common clock. The bounds give no practical time to accuracy. We leave open the effects of removing coordination, learning the game or allowing adaptive count errors.

\paragraph{Verification.}
Lean~4 verifies the counterexample, the matching upper and lower rates, and the smoothness obstruction. Appendix~\ref{app:checks} distinguishes these results from the additional tail and frequency estimates proved on paper.

\bibliography{references}
\bibliographystyle{preprint2026}
\clearpage\appendix\onecolumn

\input{conventions}
\input{proof-map}
\input{estimates}

\input{biased}
\input{accelerated}
\input{counting}
\input{roughness}
\input{speed}
\end{document}

%% file: speed-main.tex
\section{The Sharp Convergence Rate}\label{sec:speed}
The parity signal of Section~\ref{sec:packet} is fragile: adding an independent fair bit to a count makes the observed parity independent of the true count. We now ask how fast convergence can be, and whether it survives errors in the counts.

Let the row see $Y_t+e_t$ and the column see $X_t+e'_t$. The errors may be real-valued, with $|e_t|,|e'_t|\le R$. The rules use only the date and current reading. Write $\mathcal R_i(T,R)$ for the worst regret over opposing words and error sequences. Payoffs always use the true actions. In self-play fix both error sequences before sampling. By conditioning this covers any joint error law independent of the sampling uniforms.

\begin{theorem}[Optimal almost-sure rate]\label{th:speed}
Fix a competitive binary game $G$ and $\ell\ge1$. There is a pair of deterministic tables independent of $R$ satisfying, for both players and all $T,R$,
\[
 \mathcal R_i(T,R)\le C_G\min\{T,(\ell+R/\ell)\sqrt T\}.
\]
For each fixed bounded error schedule, almost surely
\[
 d_t=O_{G,\ell,R}\big(t^{-1/8}(\log\log t)^{1/2}\big).
\]
Conversely, for exact counts every pair of deterministic date-and-count tables with wordwise regret at most $C\sqrt T$ satisfies almost surely
\[
 \limsup_{t\to\infty}\frac{t^{1/8}d_t}{(\log\log t)^{1/2}}
 \ge c_{G,C}>0 .
\]
\end{theorem}

Both almost-sure rates allow any prescribed history. Regret counts the entire word from date zero. At $R=0$ the two bounds concern the same exact-count model, and the upper bound completes Theorem~\ref{t:learn}. To tolerate an unknown fixed budget set $\ell=1$. If $R$ is known one can take $\ell=\sqrt{1+R}$. The converse also applies to a fixed offset schedule by composing the tables with the offsets and using the resulting regret constant. The lower bound is a statement about the upper envelope: it cannot hold at every date, since neutral stretches may declare $d_t=0$.

\subsection{How to Signal at the Optimal Rate}
The parity packet acts at a single count scale. The faster construction instead uses smooth waves whose period grows with the dyad, so that bounded errors shift each wave by a negligible phase. Use the count $x$ of one player as a register to correct the other count $y$, both centered. The player controlling $x$ sees $y$ and can transmit its sign. The player controlling $y$ sees $x$ and can act on the signal. Let $c,s$ be cosine and sine with period $m$, and let $h$ be a sine with the longer period $D\asymp m^3$. Write $S(y)$ for a clipped sign that is linear near zero. After neutral draws to randomize the residues modulo $m$, apply three phases of $\Theta(m^2)$ simultaneous draws. The following entries are deviations divided by $u=\theta/m$, for a small constant $\theta$. Each input is the latest noisy reading.
\begin{center}\small
\renewcommand{\arraystretch}{1.12}
\setlength{\tabcolsep}{8pt}
\begin{tabular}{@{}lccc@{}}
\toprule
Coordinate & Phase 1 & Phase 2 & Phase 3 \\
\midrule
Register $x$ & $c(y)$ & $0$ & $S(y)c(y)$ \\
Target $y$ & $c(x)$ & $h(x)s(x)$ & $0$ \\
\bottomrule
\end{tabular}
\end{center}
In phase one, each deviation has mean zero on uniform input. The two first differences in the joint update leave a correlation of order $u^2$. In phase two, multiplying by $s(x)$ and averaging over $x$ moves part of that correlation into the marginal of $y$. Phase three reads the resulting cosine moment. From independent uniform residues with $h,S$ frozen, the mean displacement of $x$ has leading term
\[
 - b_m\theta^4 h(x)S(y)/m,\qquad 10^{-6}\le b_m\le1 .
\]
As in the parity packet, the drift multiplies a sign known to one player by a position known to the other. For $y$ far above zero the register is attracted to multiples of $D$. For $y$ far below zero it is attracted to half-periods. The other player therefore reads with bias $-u\cos(2\pi x/D)$. The sign of the correction is right in both cases.

A neutral stretch of length $O(m^2)$ between packets need not erase dependence to order $m^{-4}$. Instead a backward recursion subtracts the effect of the incoming residues on the expected displacement remaining. For arbitrary residues the conditional drift estimate applies to the corrected displacement. The correction telescopes, leaving a martingale and a small cost for varying $h,S$ (Appendix~\ref{app:corrector}).

\paragraph{The balance that fixes the exponent.}
A packet has standard deviation $O(m)$. Over order $m^4$ packets the signal and the noise are both on scale $m^3$. A bounded primitive prices each phase at $O_G(1+R)$ on every opposing word, so a correction costs order $m^4$. A correction now fails with a probability bounded only by a constant, so excursions over runs of cycles are controlled by an exponential supermartingale. With $\Lambda=\log\log n$, allowing excursions of order $\Lambda M$ makes their failure probabilities summable over dyads. Taking corrections of size $M\asymp\sqrt n/\Lambda$ keeps the peak $O(\sqrt n)$, and order $\Lambda^2$ cycles per dyad make the total correction exceed $\sqrt n$. These cycles fit the regret budget if $\Lambda^2m^4=O(\sqrt n)$. Taking $m\asymp n^{1/8}/\sqrt\Lambda$ makes every program deviation at most $u=\theta/m=O(n^{-1/8}\sqrt\Lambda)$; once the counts stay in the central region, this is the rate. For fixed $R$, the signaling phases on dyads immediately preceding each widening cost $o(\sqrt n)$, which lets the entry argument use a fixed radius (Lemma~\ref{lem:window}).

\paragraph{Entry under unknown errors.}
A large $R$ can make the implied bound on the counts wider than the region in which the signal operates. A second baseline evaluated with exact counts on the same actions, a likelihood ratio and the squared gain give a uniform chance of entry under actual sampling, and a summable bound on failures gives permanent agreement (Appendices~\ref{app:biased} and~\ref{app:pulses}).

\subsection{Why Faster Decay Is Impossible}
Fix exact-count tables with wordwise regret at most $C\sqrt T$, and let $W_n$ again sum the two normalized gains, now at the equilibrium $(p,q)$. On a dyad $[n,2n)$ with $n$ large put $a=n^{-1/8}\sqrt k$. We show that, whatever happened before $n$, the block contains a deviation $d_t>a$ with conditional probability at least $\tfrac12e^{-C_5k}$ whenever $k_0\le k\le c_0n^{1/8}$ and $W_n\le16\sqrt n$. Four steps lead there, and Appendices~\ref{app:sensitivity}--\ref{app:eighth} contain them in full.

\paragraph{Step 1: regret limits differences across counts.}
For each table record the least cumulative gain among words ending at each count. Incoming gains exceed it by nonnegative slacks whose expectations telescope under equilibrium sampling, and the response is a discrete derivative of this potential plus slacks. A weak-type heat estimate then shows that, near the equilibrium count, large differences of a response at lag $d$ occur at few date--count pairs (Theorem~\ref{th:weak}). Capping both deviations at $a$ and repeating a central interval of counts periodically (a shift by $d$ crosses the cut at most $d$ times per period) yields $\sum_{t,z}|u_t(z-d)-u_t(z)|^4\le Cna^3|d|$ (\eqref{eq:fourth-lag}) at every lag.

\paragraph{Step 2: the signal is also the cost.}
For probabilities $f(y),g(x)$ the incoming mass at $(x,y)$ from unit mass at each site is
\[
 1+[f(y)-f(y-1)][g(x)-g(x-1)].
\]
This is the identity behind the four-round signal, and a constant response by either player makes the defect vanish. Lemma~\ref{lem:mixed-cost} compares the capped law $K_t$ with a law $Q_t$ transporting densities bounded between $1/2$ and $3/2$. Let $j_t(z)$ sum the four squared probability differences at site $z$. Splitting the product of differences by spatial scale, using Step~1 at fine scales and averaging at coarse ones, gives for $k=n^{1/4}a^2$
\[
 \sum_{t=n}^{2n-1}\left(\sum_z j_t(z)^2\right)^{1/2}
 \le C\sqrt n\,k^2 .
\]
A region occupying a fraction $v$ of the $O(n)$ sites therefore receives total cost at most $C\sqrt v\, n k^2$, even if the region moves.

\paragraph{Step 3: from cost $k^2$ to escape probability $e^{-Ck}$.}
Lemma~\ref{lem:escapelevel} shows that, from any initial law, the capped chain leaves any deterministic sets $S_t$ of at most half the sites, which may move with $t$, with probability at least $e^{-C_5k}$. Let $e^{-w_t}$ be the expected value of a payoff that is one on exit and $e^{-M_*k}$ otherwise. A local log-sum-exp inequality bounds the energy of $w$, a sum over dates and edges of $\min(|\Delta w|^2,|\Delta w|)$, by $O(nk^2)$; the comparison cost enters only here. Because the energy is quadratic in small gradients, a budget of order $k^2$ per date permits $w$ of order $k$, not $k^2$. A Sobolev-type inequality and levels raised on successively halved intervals make this precise: at a date chosen from the law, $w$ exceeds a fixed multiple of $k$ on at most an $O(k^{-9})$ fraction of sites. The law there has $L^2$ density $O(k^4)$, so by Cauchy--Schwarz these sites carry probability $O(k^{-1/2})$. Subtracting the terminal floor gives the bound.

\paragraph{Step 4: from escape to recurrent violations.}
Project the square of radius $B\sqrt n$ about the equilibrium counts onto the torus; it occupies at most half the sites. By the regret identity, leaving it without a declaration above $a$ requires a wealth increase of $\sqrt n$, and conditional independence bounds its probability by $e^{-1/a^2}$. Backward induction on the history tree compares the capped and actual laws before any future draw is taken, giving violation probability at least $e^{-C_5k}-e^{-1/a^2}\ge\tfrac12e^{-C_5k}$ in the stated range. Take $n=2^j$ and $k=c_*^2\log(j+2)$ with $C_5c_*^2=1/2$. Then $a$ is of order $t^{-1/8}\sqrt{\log\log t}$, and the conditional violation probability is at least $1/(2\sqrt{j+2})$ at openings with $W_n\le16\sqrt n$. The blocks need not be independent. Since $W$ is a martingale with bounded increments, Lemma~\ref{lem:repeated} shows that too few violations among weighted openings occur only with probability exponentially small in the total weight $\sum_j(j+2)^{-1/2}=\infty$. Thus violations recur almost surely.

Corollaries~\ref{cor:density}--\ref{cor:adaptive} quantify the recurrence along dyad sequences fixed in advance or chosen predictably under mild decay; a subsequence chosen after seeing the blocks can be quiet.

%% file: conventions.tex
\paragraph{Proof guide.}
The disproof needs only the first row of the table. The next two rows give the sharp minimax rate for arbitrary competitive $2\times2$ games, and the fourth gives the smoothness obstruction. All regret statements use the declared mixture on every word and horizon. An almost-sure assertion for each fixed error sequence allows a different exceptional set for each sequence.

\begin{center}\small\raggedright\renewcommand{\arraystretch}{1.15}\setlength{\tabcolsep}{4pt}
\begin{tabular}{@{}>{\raggedright\arraybackslash}p{.22\linewidth}>{\raggedright\arraybackslash}p{.23\linewidth}>{\raggedright\arraybackslash}p{.34\linewidth}p{.14\linewidth}@{}}
\toprule
Conclusion & Setting & Proof dependencies & Lean coverage\\\midrule
Theorem~\ref{t:learn}, counterexample & Matching pennies, exact counts & MPS comparison below, Lemmas~\ref{lem:wordwise}--\ref{lem:entry-chain}, Corollary~\ref{cor:tail} & End to end\\
Theorem~\ref{th:speed}, upper rate & Competitive $2\times2$, fixed bounded offsets & Lemma~\ref{lem:window}, Appendices~\ref{app:multidrift}--\ref{app:pulsetransfer} & End to end\\
Theorem~\ref{th:speed}, lower rate & Competitive $2\times2$, every count pair & Theorem~\ref{th:weak}, Lemmas~\ref{lem:mixed-cost}, \ref{lem:escapelevel} and \ref{lem:repeated} & End to end$^*$\\
Corollary~\ref{cor:jointvariation}, smooth converse & Competitive $2\times2$, $\mathcal V_j\not\to\infty$ & Palindrome reflection, Lemma~\ref{lem:escapelevel}, subsequence recurrence & End to end$^*$\\
\bottomrule
\end{tabular}
\end{center}
{\small $^*$The formal proofs use a second-moment survival bound for recurrence in place of Lemma~\ref{lem:repeated}. For Corollary~\ref{cor:jointvariation} this proves infinitely many violations and the full smoothness obstruction. The positive lower density of violations is proved on paper (Appendix~\ref{app:checks}).}

\paragraph{Reading the appendices.}
Appendix~\ref{sec:mps-guide} matches the model with the conjecture and records the regret identity used in every entry argument. Appendix~\ref{app:elementary-proof} proves Theorem~\ref{t:learn} for matching pennies with explicit constants. Appendices~\ref{app:biased} and~\ref{app:pulses} prove the upper half of Theorem~\ref{th:speed}, and Appendices~\ref{app:sensitivity}--\ref{app:eighth} prove the lower half and its corollaries. Symbols are local to each appendix. In Appendix~\ref{app:elementary-proof}, $a,d,M,N,L,K$ are the parameters of Section~\ref{sec:transfer}. In Appendices~\ref{app:biased}--\ref{app:pulses}, $D_n=\ell\sqrt n$ is the baseline scale; in Appendix~\ref{app:pulses}, $m$ and $D$ are the short and long periods, $L$ is a phase length and $L_r$ a read length. In Appendix~\ref{app:sensitivity}, $\theta$ denotes an equilibrium probability. In Appendix~\ref{app:eighth}, $a=n^{-1/8}\sqrt k$ is a clipping level, $L_0$ the period multiplier, $P$ the side of the torus and $k$ the level that sets the escape probability.

\section{The Published Conjecture and the Comparison with MPS}\label{sec:mps-guide}
Unless marked v3, page numbers in this section refer to the version of record of
\citet{muthukumar2025impossibility}, \emph{Mathematics of Operations Research}
50(4), 2794--2833. The following restatement retains its quantifiers and time
convention. We write $G,H$ for its two payoff matrices and
$\widehat Q_t=t^{-1}\sum_{s\le t}J_s$,
$\widehat P_t=t^{-1}\sum_{s\le t}I_s$ for its empirical frequencies.

\paragraph{Self-agnostic feedback (Section 2.2, pp. 2798--2799).}
Player 1 chooses $P_s$ from the opposing action history $(J_1,\ldots,J_{s-1})$.
Player 2 chooses $Q_s$ from $(I_1,\ldots,I_{s-1})$.
The players sample their realized actions privately from these mixed strategies.
For a self-agnostic map $f_s$, let
\[
 \mathcal R_G(T;J_{1:T})
 =\max_{i\in\{0,1\}}\sum_{s=1}^TG(i,J_s)
  -\sum_{s=1}^TG(f_s(J_{1:s-1}),J_s).
\]
This is regret of the declared mixture, evaluated on an opposing action word.

\paragraph{Uniform regret (Definition 2, p. 2799).}
A player is uniformly no-regret when
\[
 \limsup_{T\to\infty}T^{-1}
       \max_{J_{1:T}\in\{0,1\}^T}\mathcal R_G(T;J_{1:T})\le0 .
\]
Its rate is $(\rho,c)$ when the same expression, with $T^{-\rho}$ in
place of $T^{-1}$, is at most $c$. The optimal rate used in Conjecture~1
has $\rho=1/2$ and some finite positive $c$. Thus the maximum over words
precedes the limit. The column player has the identical requirement for $H$.

\paragraph{Mean-based feedback (Definition 3, p. 2799).}
There are maps $f_s,g_s:[0,1]\to[0,1]$, allowed to depend on $s$, such that
\begin{equation}\label{eq:mps-mean}
             P_s=f_s(\widehat Q_{s-1}),\qquad
             Q_s=g_s(\widehat P_{s-1}) .
\end{equation}
The first declarations can be fixed separately.
Definition~4 on the same page imposes monotonicity of each map.
Conjecture~1 uses Definition~3 with no monotonicity requirement.

\paragraph{Competitive games (Definition 5, p. 2801).}
One allowed orientation is
\[
 \begin{gathered}
 G(0,0)>G(1,0),\qquad G(0,1)<G(1,1),\\
 H(0,0)<H(0,1),\qquad H(1,0)>H(1,1).
 \end{gathered}
\]
The other orientation reverses all four inequalities.
Our payoff pair $(r,-r)$ satisfies the displayed orientation and has
the unique equilibrium $(1/2,1/2)$.

\paragraph{Conjecture 1 (Section 4.1, p. 2814).}
The conjecture asserts that two mean-based optimal no-regret algorithms, with monotonicity optional, cannot have almost-sure convergence of their mixed strategies.
The two statements $\Prb(\text{convergence})<1$ and $\Prb(\text{convergence})=0$ differ. The construction gives probability one and therefore refutes either reading of the proposed impossibility. The algorithms may be different.

At round $t+1$, an integer opposing count $j$ equals $t$ times the observed frequency. Assign the table value to $j/t$ and interpolate linearly. Even an analytic extension into $[0,1]$ exists. For the cardinal polynomials $\ell_j$ of the frequency grid use the convex weights $\ell_j^2/\sum_i\ell_i^2$, whose denominator is positive since $\sum_i\ell_i=1$. The two policies can differ (MPS, p.~2800). In their matching-pennies example (p.~2817), $\mathbf1_{\{i=j\}}=2r(i,j)+1/2$. Constants cancel and the scale factor preserves the regret exponent. Thus the centered construction of Theorem~\ref{t:learn} satisfies all the stated conditions.

\paragraph{Preprint crosswalk.}
In \citet[Conjecture~3.12, p.~25]{mpsv3}, the authors specify uniform no-regret and the rate $(1/2,c)$ explicitly. The journal calls this optimal no-regret. The same witness satisfies both formulations with one common finite constant. The v3 counterparts are Definitions~2.1 and~2.3 (p.~6), 2.4 and~2.5 (p.~7), and~2.6 (p.~8). In particular, after $t$ actions the map for round $t+1$ is applied to the frequency through $t$. There is no shift of the count inside a nonmonotone map. At $t=0$ use constant maps at the equilibrium probabilities. Fresh private uniforms realize the independent implementations in the two versions. Independence applies conditionally within each round and does not make successive actions independent. The event in question is convergence of the pair of declared probabilities.

\subsection{Regret and the Sampled Counts}\label{sec:wealth}
Write $u_t=P_{t+1}-1/2$, $v_t=Q_{t+1}-1/2$, $\Delta y_{t+1}=J_{t+1}-1/2$, and $\Delta x_{t+1}=I_{t+1}-1/2$. A fixed row action $i$ earns $(i-1/2)y_T$. Maximizing over the two fixed actions for each player gives
\begin{align}\label{eq:reg}
 R_1(T)&=|y_T|/2-\sum_{t<T}u_t\Delta y_{t+1},\\[-2pt]
 R_2(T)&=|x_T|/2+\sum_{t<T}v_t\Delta x_{t+1}.\nonumber
\end{align}
These deterministic identities apply on any pair of action words. Their stochastic consequence uses the self-play law. With $W_0=0$, add the two signed gains to define $W_T=\sum_{t<T}(u_t\Delta y_{t+1}-v_t\Delta x_{t+1})$. Conditional on the history through $t$, the mean of the first gain is $u_tv_t$ and the mean of the subtracted gain is the same. Equivalently,
\[
 W_{t+1}-W_t=u_t(J_{t+1}-Q_{t+1})-v_t(I_{t+1}-P_{t+1}).
\]
Thus $W$ is a martingale with jumps bounded by $1/2$. Whenever both players have wordwise regret at most $C\sqrt T$, the comparator terms give the bound
\begin{equation}\label{eq:wealth}
 (|x_T|+|y_T|)/2=R_1(T)+R_2(T)+W_T\le 2C\sqrt T+W_T.
\end{equation}

%% file: proof-map.tex
\subsection{Verification Guide}\label{app:checks}
The accompanying sources in \texttt{anc/lean/} use Lean 4.34.0 and Mathlib revision \texttt{5ed29652}. The \texttt{README.md} gives replay instructions. Kernel replay covers the 366 modules. The axiom inventory of their theorem declarations uses only \texttt{propext}, \texttt{Classical.choice} and \texttt{Quot.sound}. The constructions use the infinite product of independent uniform pairs.

\paragraph{Elementary witness and uniform tail recovery.}
\texttt{CountSolution.solution} proves legality, dependence only on the opposing count, the $448\sqrt T$ bound for each word and horizon, the cycle failure estimate and almost-sure convergence from zero. The theorem \texttt{uniform\_convergence} in \texttt{RestartPlayLimit.lean} treats prescribed initial counts at the original date, and \texttt{Tail38.state\_window\_recovery} and \texttt{Tail38.prescribed\_state\_recovery} in \texttt{Tail38.lean} verify the discrete-widening form of \eqref{eq:state-window} and the primary $U_T=\max(2^{180},T^{8/9}/256)$ uniform $T^{-4}$ recovery bound of Corollary~\ref{cor:tail} (the $T\ge 2^{271},s\le T^{8/9}$ arithmetic variant is proved on paper).

\paragraph{Raw competitive games and sharp upper construction.}
\texttt{Plan34.sharp\_upper37} chooses a normalized game table pair for any interior $(p,q)$ and $\ell\ge1$; its \texttt{WordGuarantee} ranges over all words, horizons and error schedules, and \texttt{Plan34.Game.traces37} discharges the path and probability premises across washes, packets, reads and idle prefixes. In \texttt{CompetitiveGame38.lean}, \texttt{unique\_interior\_nash}, \texttt{oriented\_regret\_eq}, \texttt{meanBasedMap\_at\_count}, and \texttt{sharp\_upper\_raw} formalize arbitrary unnormalized $2\times2$ competitive games (both orientations of MPS Definition~5), piecewise-linear mean-based frequency maps on $[0,1]$, affine regret invariance, and the full upper rate on raw payoff matrices parameterized by centered noisy counts $(Y_s+e_s)-sq$ and $(X_s+e'_s)-sp$ (completing Theorem~\ref{t:learn} at $R=0$).

\paragraph{Sharp lower obstruction and general four-edge escape.}
Theorem~\ref{th:weak} is checked in \texttt{Join30.both}. \texttt{Limits30.sharp\_lower31} gives the extended-real limsup in Theorem~\ref{th:universal-eighth} for normalized payoffs, and \texttt{CompetitiveGame38.sharp\_lower\_raw} lifts it to arbitrary raw competitive payoff matrices. While \texttt{Limits30} uses the product-kernel projection with $P\ge\sqrt n$ and a second-moment dyad survival recurrence in place of Lemma~\ref{lem:repeated}, \texttt{EscapeFourEdge38.exit\_moving\_sets} in \texttt{EscapeFourEdge38.lean} independently verifies the full general correlated four-edge version of Lemma~\ref{lem:escapelevel} for arbitrary initial distributions on the torus and arbitrary aspect ratio $b_0\sqrt n\le P\le\sqrt{Un}$.

\paragraph{Simultaneous variation and smooth-response impossibility.}
In \texttt{JointVariation38.lean}, \texttt{palField\_fourth\_sum} verifies seam-free palindrome periodization, \texttt{simultaneous\_variation} proves infinite breach recurrence along any strictly increasing deterministic dyad subsequence in normalized coordinates using \texttt{Flux36} and \texttt{Fourth36}, \texttt{convergence\_requires\_unbounded\_variation} proves $\Prb(d_t\to 0)>0\Rightarrow\mathcal V_j\to\infty$, and \texttt{smooth\_impossibility} proves $\Prb(d_t\to 0)=0$ under datewise alternating $O(t^{-1/2})$ central-band count smoothness. \texttt{AdaptiveHits.anytime} verifies the finite-tree crossing bound behind adaptive selection; the positive-lower-density refinement of Corollary~\ref{cor:jointvariation} via Lemma~\ref{lem:repeated}, Corollaries~\ref{cor:density}--\ref{cor:adaptive}, and the independent-marginal total-variation comparisons in Section~\ref{sec:discussion} and Appendix~\ref{app:separation} are proved on paper.

%% file: estimates.tex
\section{Finite Estimates for Matching Pennies}\label{app:elementary-proof}

The rule and its fixed-sign localization bound are in Sections~\ref{sec:packet} and~\ref{sec:transfer}. Here we keep all constants for the recovery probability in Corollary~\ref{cor:tail}.

\subsection{Regret on Every Interval}
\input{wordwise-core}
\subsection{From a Live Sign to the Unrestricted Comparison}
\input{physical-checks-core}
\input{cycle-and-entry-core}
\input{scale-details-core}
\input{entry-tail}

%% file: wordwise-core.tex
\paragraph{Protection against every opposing sequence.}
The estimate below also covers stopping in the middle of a packet or read.
\begin{lemma}[Explicit regret accounting]\label{lem:wordwise}
Put $A(s)=|s|/2$. On any subinterval of $\ell\le n$ draws in a dyad $[n,2n)$ of width $K$, let $s_0,s_\ell$ be the opening and closing centered opposing counts, and let $G$ be the declared-mixture gain with the player's payoff orientation. Then
\begin{equation}\label{eq:dyad-budget}
 A(s_\ell)-A(s_0)-G
 \le (K/2+1/4)\sqrt n+E_{n,K},
\end{equation}
where a skipped dyad has $E_{n,K}=0$, and otherwise
\begin{align}\label{eq:perturb-budget}
 E_{n,K}
 &=2Np_na+\frac{Nad}{2}+\frac{NLa}{2d}
       +\frac{NLa}{4K\sqrt n}
 \le 20n^{0.45}.
\end{align}
In particular both policies satisfy $R_i(T)\le448\sqrt T$ for every word and every integer $T\ge1$.
\end{lemma}
\begin{proof}
The derivative of $V_{n,K}$ is $1/\sqrt n$-Lipschitz. Write $\Delta s_i=s_{i+1}-s_i\in\{-1/2,1/2\}$. After orienting the gain for matching or mismatching, the baseline contributes $\sum_i V_{n,K}'(s_i)\Delta s_i$. Taylor's inequality gives
\[
 A(s_\ell)-A(s_0)-G_{\rm base}
 \le (A-V_{n,K})(s_\ell)-(A-V_{n,K})(s_0)
       +\frac{\ell}{8\sqrt n}.
\]
Since $0\le A-V_{n,K}\le(K/2+1/8)\sqrt n$, this is at most the baseline term in \eqref{eq:dyad-budget}. The argument applies to arbitrary endpoints, including those inside a packet, preparation, read, or idle interval.

Each player has two possibly biased draws per packet in each of its two roles, hence at most $4Np_n$ such draws in a dyad. Each changes its oriented gain by at most $a|\Delta s_i|=a/2$. Their total charge is at most $2Np_na$, including any fragments cut off at either endpoint.

On a read the perturbation, up to its payoff orientation, is $f(s)=a\chi(s)b(s)$. The mean-zero triangular wave $b$ has a periodic primitive $\mathcal B$ with $|\mathcal B|\le d/8$: take $\mathcal B(0)=0$ and integrate on one period. The extrema are $\mathcal B(d/4)=d/8$ and $\mathcal B(3d/4)=-d/8$. Since $0\le\chi\le1$ and its total variation is two, integration by parts on every real interval $[u,v]$ gives
\[
 \left|\int_u^v f(s)\,ds\right|
 \le a\left(|\chi(v)\mathcal B(v)|+|\chi(u)\mathcal B(u)|
                 +\int_u^v|\chi'(s)\mathcal B(s)|\,ds\right)
 \le ad/2.
\]
Moreover $\operatorname{Lip}(b)=4/d$ and $\operatorname{Lip}(\chi)=2/(K\sqrt n)$, so
\[
 \operatorname{Lip}(f)\le a\left(4/d+2/(K\sqrt n)\right).
\]
For a primitive $F$ of $f$ and any fragment of $l$ read draws, Taylor's inequality therefore gives
\[
 \left|\sum_{i<l}f(s_i)\Delta s_i\right|
 \le |F(s_l)-F(s_0)|+\frac{l}{8}\operatorname{Lip}(f)
 \le \frac{ad}{2}+\frac{la}{2d}+\frac{la}{4K\sqrt n}.
\]
A player makes one read per cycle. An arbitrary dyad subinterval meets at most $N$ reads, each in one contiguous fragment and with total length at most $NL$. Summing these bounds proves the first line of \eqref{eq:perturb-budget}.

For every $n\ge1$, the parameter definitions imply
\[
 N\le2n^{0.11},\quad p_n\le2n^{0.35},\quad
 a\le n^{-0.01},\quad La\le M+a\le3n^{0.48},\quad
 \tfrac12n^{0.30}\le d\le4n^{0.30}.
\]
For the last bounds, nearest-multiple rounding has error at most two when $n^{0.30}\ge2$. When it is below two the selected positive multiple is four. Thus the four terms of $E_{n,K}$ are at most
$8n^{0.45}$, $4n^{0.40}$, $6n^{0.29}$, and $\tfrac32n^{0.09}$, respectively. Their sum is at most $20n^{0.45}$.

Comparator increments telescope across dyads. The ordinary charge is at most $20.75\sqrt n$. Widenings add at most $127.5\sqrt n$ and are separated by a factor $2^{30}$ in time. Thus for every horizon,
\[
 R_i(T)\le \tfrac14+
 \left(20.75(2+\sqrt2)+\frac{127.5}{1-2^{-15}}\right)\sqrt T <448\sqrt T.
\]
We retain the uniform constant 448 to match the looser dyadic bound $52n^{0.45}$ certified in \texttt{WordHorizon.lean}.
\end{proof}

\paragraph{A second route to every horizon.}
The formal proof needs only full dyads. Extend any opposing word by a current majority bit, breaking ties in favor of one. The comparator increases by $1/4$ and the declared gain by at most $1/4$. Regret cannot decrease. Repeating until the dyad ends bounds the original prefix even when its self-play probability is zero. The argument applies separately to each player.

%% file: physical-checks-core.tex
\paragraph{Checking the sign restriction.}
The sign used by the actual register generator is the current target sign at the fourth draw. Its possible variation has a measurable effect. At date $160$, start the raw counts at $(Z,U)=(87,80)$, set $d=40$, $a=1/8$, and run Table~\ref{tab:four-round} in isolation, with baseline zero and cutoff one. The target starts exactly at zero after centering. Summing the $2^8$ paths with this live sign gives $\E[Z'-Z-2]=1/16$. Holding its sign at $+1$ would give $-8a^4=-1/512$. At the same register location and $U=140$ the target sign is fixed throughout and the expectation equals $-1/512$. With this latter start, replacing either the entire second, third, or fourth draw by neutral coins gives zero register drift in each case. The sign reversal also occurs on the scheduled calendar. At the opening $n=4096$ of an ordinary dyad, $(Z,U)=(2051,2048)$ and $d=12$. Starting at count $2045$ in each coordinate at date $4090$ after alternating both action words, six register ones and an alternating target word reach this opening with positive probability: throughout these paths the declarations are strictly interior. The first packet fits the cycle, and its eight signs have the same likelihood factors as in the tie example above ($h_*=1$ on all paths). Hence the live drift is again $1/16$ and its frozen counterpart is $-1/512$. Starting the same scheduled packet at $(X,Y)=(2114,2048)$ illustrates the role of the cutoff. The column generates the register. Its first declaration is $1/2-(66-64)/64=15/32$ although the unrestricted register starts with a fair draw. This opening is reachable: alternate both words for $3964$ draws, then take $132$ row ones and alternate the column word. All probabilities on the prefix are interior (the largest preceding centered row count is $65.5<1.5\sqrt{2048}$).

Lemma~\ref{lem:real-cycle} controls small targets by their maximum displacement. For a large target it first proves that the sign persists and then uses the fixed-sign calculation to locate the register.

%% file: cycle-and-entry-core.tex
\paragraph{An explicit common scale.}
All logarithms below are natural. Put
\begin{equation}\label{eq:explicit-scale}
 n_*=2^{180},\qquad B_n=0.249n^{0.48},\qquad
 B'_n=d/32,\qquad e_n=4p_na+a+B_n.
\end{equation}
At this scale a preparation and a read fit into each half of a cycle. The cycle noise allowance $e_n$ is at most $M/4$ and the read noise allowance $B'_n$ is at most $d/32$. The first margin keeps a distant target on one side of zero for the entire correction. The second keeps the read in the portion of the grid with inward bias. Appendix~\ref{sec:elementary-scales} verifies the numerical inequalities, including the margins for transfer between dyads.

\begin{lemma}[Control over one cycle]\label{lem:real-cycle}
On a dyad with $n\ge n_*$, fix consecutive scheduled boundaries $n\le\tau<\tau'\le2n$. The last draw uses the state at $\tau'-1$ and produces the state at $\tau'$.
Start at the actual counts at $\tau$ and run the packet, read and idle rules with declarations $1/2+\delta_t$ everywhere. Write $\widetilde H_s$ for the larger absolute centered count in this unrestricted run and $H=\widetilde H_\tau$. Conditionally on the sampling uniforms through $\tau$ (and hence also on the action history through $\tau$), an event of probability at least $1-n^{-5}$ gives both bounds
\begin{equation}\label{eq:coreD}
 \widetilde H_{\tau'}\le\max\{4M,H-M/2\},\qquad
 \max_{\tau\le s\le\tau'}\widetilde H_s\le H+2M .
\end{equation}
For $n\ge 2^{210}$ the failure bound improves to $n^{-20}$. Both estimates are uniform in the opening and cycle index. More generally, for each $b>0$ the failure probability is $O_b(n^{-b})$. With common sampling uniforms, actual play agrees throughout any such cycle whose unrestricted peak is at most $K\sqrt n/2$.
\end{lemma}
\begin{proof}
Generate the two actions at each date by comparing two fresh independent uniform variables with their declarations. Let $\mathcal U_s$ be the sigma-field generated by these uniforms through date $s$. This filtration contains the action history $\mathcal F_s$. A uniform conditional bound given $\mathcal U_\tau$ gives the same bound given $\mathcal F_\tau$ by the tower property. The boundary times and the starts of both preparations and reads are deterministic. Indeed, $2(4p_n+L)=O(n^{0.49})$, whereas the shortest cycle has length $\lfloor n/N\rfloor\asymp n^{0.89}$.

\emph{Two comparisons within the unrestricted cycle.} At the start $\alpha$ of each preparation, copy both counts of the unrestricted run. On this comparison path use the cycle-opening sign $S=\sgn_+(\xi_\tau)$ of the target coordinate $\xi$ at every fourth packet draw. All other rules use the comparison's own counts and the same uniforms. In particular, the second comparison starts from the state reached by the unrestricted run after the first read. Given $\mathcal U_\alpha$, the initial state and $S$ are known and the future uniforms are fresh. Thus \eqref{eq:coreC} bounds the conditional probability that the comparison's final register distance from the grid for $S$ exceeds $d/32$. The bound is uniform in the sign and counts. Taking conditional expectation given $\mathcal U_\tau$ gives the same bound for each preparation, even when the unrestricted target can change sign.

\emph{One event for all phases.} For either unrestricted centered coordinate $\xi$, let $p_j$ be its conditional probability of an action one on draw $j+1$, and $A_{j+1}$ its sampled action. On any interval $[u,s]$,
\[
 \xi_s-\xi_u=\sum_{j=u}^{s-1}(p_j-1/2)+D_{u,s},
 \qquad D_{u,s}=\sum_{j=u}^{s-1}(A_{j+1}-p_j).
\]
The increment $A_{j+1}-p_j$ has conditional mean zero and lies in an interval of length one. Its conditional log moment generating function at $\theta$ is at most $\theta^2/8$: its value and derivative vanish at zero and its second derivative is a tilted Bernoulli variance, at most $1/4$. Consequently $\exp(\theta D_{u,s}-(s-u)\theta^2/8)$ is a nonnegative supermartingale for $s\ge u$. Stop at the first crossing of $z$ or at $u+\ell$, use $\theta=4z/\ell$ and repeat for $-D$. This gives
\[
 \Prb\left(\max_{u\le s\le u+\ell}|D_{u,s}|>z\mid\mathcal U_u\right)
 \le 2\exp(-2z^2/\ell).
\]
Require both frozen localizations, both unrestricted coordinate maxima over the cycle bounded by $B_n$, and both register maxima over their respective reads bounded by $B'_n$. Write $C_n=\lceil n/N\rceil$ and let $\pi_n$ denote the right side of \eqref{eq:coreC}. Taking expectations at each deterministic start back to $\mathcal U_\tau$ and adding the six failure probabilities gives the following bound. We retain a factor for each prefix so that even a union of fixed-time bounds, as used in the formal proof, suffices.
\begin{equation}\label{eq:cycle-failure}
 2\pi_n+4(C_n+1)\exp(-2B_n^2/C_n)+4(L+1)\exp(-2(B'_n)^2/L)
 \le n^{-5}.
\end{equation}
Appendix~\ref{sec:elementary-scales} verifies the last inequality and superpolynomial decay. The event was defined on the entire unrestricted run before testing any sign. All subsequent bounds in this proof are pathwise on this event.

\emph{The whole-cycle displacement.} Each coordinate has two potentially biased draws per packet in either role. Its total absolute predictable displacement in both preparations is therefore at most $4p_na$. Its own target read contributes at most $aL$ in absolute value, and its other read and the idle draws have zero bias. These bounds hold for every prefix. Since $M\le aL\le M+a$,
\[
 \max_{\tau\le s\le\tau'}|\xi_s-\xi_\tau|
 \le M+e_n,\qquad e_n=4p_na+a+B_n .
\]
We used $e_n\le M/4$ from \eqref{eq:scale-tests} and $B'_n=d/32$ from \eqref{eq:explicit-scale}. This proves the peak bound, including the idle tail.

\emph{The sign used on the read.} If $|\xi_\tau|\le2M$, the displacement bound gives $|\xi_{\tau'}|\le3M+e_n\le4M$. If $|\xi_\tau|>2M$, it gives $\sgn_+(\xi_s)=S$ through the entire cycle. During this target's preparation the unrestricted and frozen paths agree by induction on the draws: from equal counts their declarations coincide, including at draw four, and their common uniforms give equal actions. The unrestricted register thus starts the read within $d/32$ of the grid for $S$. Its bias on the read is zero. Its distance from the read-start position is at most $B'_n$ at every read prefix, hence its distance to that grid is at most $d/16$. The triangular wave satisfies $S b(z)\ge 1-4(d/16)/d=3/4$ there for either grid. Each of the $L$ target draws on the read contributes at most $-3a/4$ to the predictable displacement in direction $S$. The target retains its sign at $\tau'$, so
\[
 |\xi_{\tau'}|-|\xi_\tau|
 =S(\xi_{\tau'}-\xi_\tau)
 \le -3aL/4+4p_na+B_n\le-M/2 .
\]
Applying the two cases separately to both coordinates proves the endpoint bound.

Finally, compare the unrestricted cycle with the actual cycle. From equal counts inside the closed square of radius $K\sqrt n/2$, both cutoffs equal one and both baselines equal $1/2$. The declarations and the next sampled actions therefore agree. Starting at $\tau$, induction up to $\tau'$ gives the asserted agreement whenever the unrestricted peak fits in the square.
\end{proof}

\begin{lemma}[Almost-sure entry and permanent control]\label{lem:entry-chain}
Almost surely there is a widening dyad $[n,2n)$ from whose opening actual play agrees on every cycle with the unrestricted run started at that cycle's actual opening. At $2n$ the actual radius is at most $4M_n$. On every subsequent dyad $[m,2m)$ it opens at most $4M_m$ and stays at most $6M_m$, where $M_m=\lceil m^{0.48}\rceil$.
\end{lemma}
\begin{proof}
Write $H_t=\max(|x_t|,|y_t|)$ for the actual radius. We first obtain arbitrarily late widening openings small enough for the peak bound of Lemma~\ref{lem:real-cycle}.

\emph{Regret before a widening.} Take $n=2^{30i}$. On a preceding dyad with opening $m$, the baseline estimate above costs $(K_m/2+1/4)\sqrt m$ per player. Charge $(3/4)\sqrt m$ on every dyad and an extra $(255/2)\sqrt m$ on earlier widenings. Since the comparator increments telescope, division by $\sqrt n$ gives the following bound for either player's total baseline cost up to $n$, apart from the first fair draw:
\[
 \tfrac34\sum_{j\ge1}2^{-j/2}
 +\tfrac{255}{2}\sum_{h\ge1}2^{-15h}
 =\tfrac34(\sqrt2+1)+\frac{255}{2(2^{15}-1)}<1.82 .
\]
Lemma~\ref{lem:wordwise} gives $E_{m,K}\le20m^{0.45}\le\sqrt m$ for $m\ge2^{90}$, because $20\cdot2^{-4.5}<1$. On earlier dyads the perturbation changes the gain by at most $1/16$ per draw, so their total cost is at most $2^{86}$. The first fair draw costs at most $1/4$. Consequently, at every widening start $n\ge2^{180}$, each player's regret satisfies
\begin{equation}\label{eq:pre-widen-regret}
 \frac{R_i(n)}{\sqrt n}
 \le1.82+(\sqrt2+1)+\frac{2^{86}+1/4}{\sqrt n}
 <1.82+2.42+1<6.
\end{equation}
Here $\sum_{j\ge1}2^{-j/2}=\sqrt2+1$ sums the dyads strictly before $n$. Thus $R_i(n)\le6\sqrt n$ at every widening start above $n_*$. By \eqref{eq:reg},
\[
 \tfrac12(|x_n|+|y_n|)=R_1(n)+R_2(n)+W_n.
\]
It follows that $W_n\le20\sqrt n$ implies $H_n\le64\sqrt n$. Call this wealth test a success.

\emph{Testing at several widenings.}
For $k$ consecutive widening openings put $\rho=2^{-15}$ and $c_h=\sum_{i:n_i\ge h}n_i^{-1/2}$. The calculation in Section~\ref{sec:transfer} gives $\sum_h c_h^2\le k(1+\rho)/(1-\rho)$. Martingale orthogonality and the bound one on the absolute increments give
\begin{equation}\label{eq:no-opening}
 \Prb\{W_{n_i}>20\sqrt{n_i}\ \text{for all }i\le k\}
 \le \frac{1+\rho}{400k(1-\rho)}.
\end{equation}
Intersecting the probability-one conclusions over all deterministic starting indices gives arbitrarily late successes.

\emph{All later comparisons.} For every deterministic cycle, realize Lemma~\ref{lem:real-cycle} from its actual starting counts using that cycle's uniforms, regardless of earlier outcomes. Integrating its uniform conditional failure bound and summing over cycles gives
\[
 \sum_{j\ge180}N(2^j)(2^j)^{-5}
 \le2\sum_{j\ge180}2^{-4.89j}<\infty .
\]
By the first Borel--Cantelli lemma, almost surely every cycle after some finite dyad has a successful comparison event. Intersect this with the preceding probability-one event. On each path in the intersection choose a successful widening above $n_*$ and later than the last failed comparison. This pathwise choice need not be a stopping time. No conditional expectation or optional-stopping argument is taken at the selected widening. We allow $H_n\le80\sqrt n$ to accommodate prescribed histories as well. Three inequalities finish the pathwise argument: $80\sqrt n+2M_n<128\sqrt n$ fits the first peak inside the wider cutoff, $NM_n/2\ge80\sqrt n$ pays for the initial displacement, and $6M_m<\sqrt m/2$ fits later peaks inside the ordinary cutoff.

\emph{Entry on the widening.} Write $h_i$ for the actual radius at cycle boundary $i$, so $h_0\le80\sqrt n$. We claim $h_i\le\max\{4M_n,h_0-iM_n/2\}$. This holds at $i=0$. Given the bound at $i<N$, the unrestricted cycle started there has peak at most $h_i+2M_n\le80\sqrt n+2M_n<128\sqrt n$. All these inequalities follow from \eqref{eq:scale-tests}. This peak fits the widening square. Lemma~\ref{lem:real-cycle} therefore transfers the endpoint bound to the actual counts:
\[
 h_{i+1}\le\max\{4M_n,h_i-M_n/2\}
 \le\max\{4M_n,h_0-(i+1)M_n/2\}.
\]
This proves agreement and the claimed bound for all $N$ cycles. Since $NM_n/2\ge80\sqrt n$ by \eqref{eq:scale-tests}, $H_{2n}=h_N\le4M_n$.

\emph{Handoff and permanence.} At $m=2n$, $H_m\le4M_n\le4M_m$. From any cycle opening of radius at most $4M_m$, the unrestricted peak is at most $6M_m<\sqrt m/2$ by \eqref{eq:scale-tests}. This fits either width. Actual play thus agrees on that cycle and its endpoint radius is again at most $4M_m$. Induction over cycles gives $H_{2m}\le4M_m\le4M_{2m}$, the hypothesis for the next dyad. This proves permanence. All declarations from the selected widening onward differ from $1/2$ by at most the current dyad's $a$, which tends to zero.
\end{proof}

%% file: scale-details-core.tex
\subsection{How the Cycle Length Affects the Onset}\label{sec:elementary-scales}
The largest source of noise in the cycle estimate is the idle part, when both players sample fair coins. For $N=\lceil n^\eta\rceil$, a deviation comparable to $M$ has a concentration exponent of order $M^2 N/n\asymp n^{\eta-0.04}$. Increasing $\eta$ also raises the preparation charge to order $n^{\eta+0.34}$. Thus $0.04<\eta<0.16$ leaves room for both concentration and a sub-square-root charge. We use $0.11$, for which the two powers are $0.07$ and $0.45$.

\paragraph{A common sufficient scale.}
Write $x=\log_2 n\ge180$. Rounding changes the period by at most two. The ceilings and the cap $a=\min(1/8,n^{-0.01})$ give
\begin{gather*}
 n^{0.48}\le M\le(1+1/256)n^{0.48},\quad p_n\le2n^{0.35},\quad
 n^{0.11}\le N\le 2n^{0.11},\\
 0.999 n^{0.30}\le d\le1.001n^{0.30},\qquad C_n\le1.01 n^{0.89}.
\end{gather*}
In fact $M\le n^{0.48}+1$. Thus $L\le8.01n^{0.48}$ for $x\le300$ and $L\le1.01n^{0.49}$ thereafter. Both corrections fit since $2(4p_n+L)\le33n^{0.49}\le n^{0.89}/4\le\lfloor n/N\rfloor$. The deterministic margins are
\begin{equation}\label{eq:scale-tests}
 e_n/M\le8n^{-0.14}+n^{-0.49}+0.249<1/4,\quad
 NM/2\ge80\sqrt n,\quad 6M<\sqrt n/2.
\end{equation}
For the last two use $n^{0.09}>160$ and $n^{0.02}\ge2^{3.6}>12(1+1/256)$. In particular $80\sqrt n+2M<128\sqrt n$.

The exponents for the two noise tests satisfy
\[
 \frac{2B_n^2}{C_n}\ge 0.1227 n^{0.07},\qquad
 \frac{2(B'_n)^2}{L}\ge\frac{0.999^2}{512}
 \begin{cases}
 n^{0.12}/8.01 & x\le300,\\
 n^{0.11}/1.01 & x>300 .
 \end{cases}
\]
For $(x_0,q)=(180,5)$ or $(210,20)$ each lower bound exceeds $(q+1)\log n+10$ throughout $x\ge x_0$. At $180$ both exceed $760$ and at $210$ both exceed $3200$. The powers divided by $\log n$ increase, and the second formula increases at the switch.
For the frozen comparison,
\[
 5a^8p_n-a^4d/2\ge a^4d\left(5a^4 n^{0.05}/1.001-1/2\right)\ge 0.12a^4d.
\]
Indeed $a^4 n^{0.05}$ increases from $2^9/8^4$ to $8$ and then equals $n^{0.01}$. Likewise $a^4d/32\ge 0.999\min(n^{0.30}/8^4,n^{0.26})/32>21\log n+10$ throughout. Since $2/(5a^8)\le n$, \eqref{eq:coreC} and $C_n+1,L+1\le 2n$ bound the sum in \eqref{eq:cycle-failure} by $20e^{-10}n^{-q}<n^{-q}$. Every exponent grows at least as a positive power of $n$, giving the claim for fixed $b$.

%% file: entry-tail.tex
\subsection{A Uniform Bound for the Entire Future}\label{sec:entry}
Write $\Prb_{s,i,j}$ for the continuation law of the elementary matching-pennies pair with its original clock, given legal raw counts $(i,j)$ at state date $s$ and fresh private uniforms thereafter. Set $D_s=|i-s/2|+|j-s/2|$. This formulation also permits a prescribed history of probability zero under self-play.

\begin{corollary}[Recovery from a prescribed count state]\label{cor:tail}
For every integer $T\ge 2^{181}$,
\[
 \sup_{\substack{0\le s\le U_T,\,0\le i,j\le s\\D_s\le T^{4/9}}}
 \Prb_{s,i,j}\!\left(\exists\,t\ge T:\ d_t>(2/t)^{1/100}\ \text{or}\ H_t>6\lceil t^{0.48}\rceil\right)\le T^{-4}.
\]
Here $U_T=\max(2^{180},T^{8/9}/256)$. This covers every history of length at most $T^{4/9}$. For $T\ge2^{271}$ one may also allow $s\le T^{8/9}$ with the same restriction on $D_s$. More generally, choose $U\ge\max\{2^{180},s,D_s^2/256\}$ and let $k\ge1$ count the widening dates in $[U,T/2]$. For a given start satisfying these conditions the exit probability is at most
\begin{equation}\label{eq:state-window}
 \exp(-1520k)+2U^{-24/5}.
\end{equation}
\end{corollary}
\begin{proof}
\emph{Restart without a forced-prefix charge.}
On the suffix from $s$ to a tested widening $n_i$, each comparator increment less declared gain is at most $6\sqrt{n_i}$. Indeed, Lemma~\ref{lem:wordwise} holds on every dyad fragment, so the same sum of nonnegative charges as in \eqref{eq:pre-widen-regret} bounds this suffix, including a possible initial fair draw. Write $Z_{s,n_i}$ for the sum of the wealth increments in \eqref{eq:reg} after $s$. Telescoping the two comparator increments gives
\[
 H_{n_i}/2\le (|x_{n_i}|+|y_{n_i}|)/2
 \le D_s/2+12\sqrt{n_i}+Z_{s,n_i}.
\]
Thus a miss, $H_{n_i}>80\sqrt{n_i}$, forces $Z_{s,n_i}>20\sqrt{n_i}$ because $D_s\le16\sqrt{n_i}$. We use the weaker threshold $(39/2)\sqrt{n_i}$ below.

\emph{Joint misses.}
Write $\Delta W_h=W_h-W_{h-1}$ and take the deterministic weights $c_h$ of Lemma~\ref{lem:entry-chain} for the $k$ tests. Given the history before draw $h$, the two centered actions are independent and their respective multipliers in the wealth increment are $u_{h-1}$ and $-v_{h-1}$. Applying the range-one estimate from Lemma~\ref{lem:real-cycle} separately to the two actions gives
\[
 \E[\exp(\theta c_h\Delta W_h)\mid\mathcal F_{h-1}]
 \le\exp\{\theta^2 c_h^2(u_{h-1}^2+v_{h-1}^2)/8\}
 \le\exp(\theta^2 c_h^2/16).
\]
Put $\Gamma=(1+\rho)/(1-\rho)$, $\rho=2^{-15}$. Iterating over $s<h\le n_k$ gives a moment bound $\exp(\theta^2 k\Gamma/16)$ for $\sum_i Z_{s,n_i}/\sqrt{n_i}$. Shared draws enter through $\sum_{h>s}c_h^2\le k\Gamma$. On a joint miss the sum exceeds $39k/2$. Markov's inequality with $\theta=156/\Gamma$ bounds the probability by $\exp(-1521k/\Gamma)\le\exp(-1520k)$.

\emph{No further exit.}
Let $2^{30m}$ be the first test in the window. Sum the failure bounds at all scheduled openings from this test onward. On dyad $2^{30m+\ell}$ the number of cycles is at most $2^{6m+\ell}$, since this integer dominates the unrounded cycle count. The sum is at most
\[
 \sum_{\ell\ge0}2^{6m+\ell}2^{-5(30m+\ell)}
 \le2\cdot 2^{-144m}\le2U^{-24/5}.
\]
On the complement, any successful widening yields permanent coupling by Lemma~\ref{lem:entry-chain}. The selected widening ends by $T$. On each later dyad $n\le t<2n$ the deviation is at most $a\le n^{-1/100}\le(2/t)^{1/100}$ and $H_t\le6M_n\le6\lceil t^{0.48}\rceil$. This proves \eqref{eq:state-window} without conditioning on which widening succeeded.

\emph{Counting the eligible dates.}
Put $x=\log_2T$ and first take $U=U_T$. The width tests have indices divisible by $30$ in $[\max(180,8x/9-8),x-1]$. For $181\le x\le211.5$ the interval contains $180$. Thereafter its length is $x/9+7>30$, so $k\ge1$ and $x<270(k+1)-63$. In either case $x<541k$. The start condition ensures that all tests occur after or at $s$, even for a balanced start. Since $4\cdot541\log 2+\log 2<1520$, the first term in \eqref{eq:state-window} is at most $T^{-4}/2$. For the second use $2U^{-24/5}\le 2^{1+192/5}T^{-64/15}\le T^{-4}/2$.

For $x\ge271$ and the longer histories take $U=T^{8/9}$. The interval $[8x/9,x-1]$ contains $270$ through $x=279$. Subsequently its length is at least $30$, so $x<270(k+1)+9$. For $k\ge2$ this gives $x<541k$. For $k=1$ it gives $x<549$, and $541\le x<549$ would include both $510$ and $540$. The same two error bounds follow. Finally $D_s\le s$ and $T^{4/9}\le U_T$. For any fixed restart the decreasing events of an exit after $T$ have probabilities tending to zero, proving almost-sure eventual accuracy.
\end{proof}

%% file: biased.tex
\section{Regret and Entry with an Unknown Error Bound}\label{app:biased}

We prove the upper bound of Theorem~\ref{th:speed}. Put $\kappa=\min(p,1-p,q,1-q)$ and fix $\ell\ge1$. Start at equilibrium. On state dates $n\le t<2n$, $n=2^j$, use scale $D_n=\ell\sqrt n$. Set $K=1$ except at $j=j_i=2^i$, $i\ge1$, where $K=K_*=256/\kappa$. These wider regions let the players start correcting both counts. On the $i$ dyads just before each widening, the correction procedure will incur a smaller charge.

\paragraph{The rule.}
Write $z$ for the centered opposing count, $Y_t-tq$ for the row and $X_t-tp$ for the column, and $\widetilde z$ for its reading. Take $(I,\sigma)=([-p,1-p],1)$ for the row and $([q-1,q],-1)$ for the column. The comparator is $A(z)=\max_{w\in I}wz$. Let $c(z)$ be a maximizing endpoint and put
\[
 V(0)=0,\quad V'(z)=c(z)\big(1-e^{-(|z|/D_n-K)_+}\big),\qquad
 \chi(z)=\min\{1,(3-4|z|/(KD_n))_+\}.
\]
The player deviates from the equilibrium probability by
\begin{equation}\label{eq:blind-baseline}
 \sigma V'(\widetilde z)+\chi(\widetilde z)\delta_t(\widetilde z).
\end{equation}
The program $\delta_t$ of Appendix~\ref{app:pulses} has magnitude at most $\kappa/2$. The two terms have disjoint nonzero supports. All probabilities are legal. Within $|\widetilde z|\le KD_n/2$ only the program operates, at full strength.

\paragraph{Wordwise bound.}
On a dyad fragment the regret increment is the increment of $A$ minus the sum of signed gains, each equal to $\sigma$ times the deviation times $\Delta z$. The derivative $V'$ is $1/D_n$-Lipschitz and $0\le A-V\le(K+1)D_n$ by integration. Thus Taylor's inequality along the true path and $|\widetilde z-z|\le R$ charge the baseline at most
\[
 (K+1)D_n+(1+R)n/D_n .
\]
Appendix~\ref{app:pulses} bounds the program cost on every fragment by $(1+R)\sqrt n/\ell$. On $j_i-i\le j<j_i$ it gives $o(\sqrt n)$ for fixed $R$, a separate estimate needed for entry. Write $C_b=(256/\kappa+1)\ell+2(1+R)/\ell$. Including date zero and the unfinished dyad gives at most $(1+4C_b)\sqrt T$ by geometric summation. Combining with $2T$ yields, in normalized payoffs,
\[
 \mathcal R_i(T,R)\le (1100/\kappa)\min\{T,(\ell+R/\ell)\sqrt T\}.
\]

\begin{lemma}[Entry]\label{lem:window}
For each fixed pair of bounded error sequences, after any prescribed prefix, almost surely at arbitrarily late widenings $n$,
\[
 H_n:=\max\{|X_n-np|,|Y_n-nq|\}\le48D_n/\kappa .
\]
\end{lemma}
\begin{proof}
Let $W_t$ sum both players' signed gains through $t$. The comparator identity gives $\kappa H_t\le R_1(t)+R_2(t)+W_t$. After the prescribed prefix, conditional independence cancels the two expected gains. Their sum has magnitude at most two. Put $s=n/2^a$ for a fixed positive even $a$. Conditional on any history through $\sqrt s$ beyond the prefix, $W_{\sqrt s}\le2\sqrt s$ and the next $s-\sqrt s$ gains have sum at most $6\sqrt s$ with probability at least $8/9$ by Chebyshev. Choose $a$ so large that the two regret bounds through $s$ plus $8\sqrt s$ total at most $D_n$.

On $[s,n)$ evaluate a second pair of declarations on the \emph{same} actions. Use the true count only in $V'$ and keep the noisy inputs everywhere else. For late $i$ each dyad $b$ in this window has $K=1$, $R\le D_b/4$ and program cost at most $D_b$. Each reference regret increment costs at most $4D_b$ by the wordwise argument with exact baseline. Write $v$ for the running sum of both reference gains, starting at zero. After a successful first test, $v_n^2\le64n$ suffices for entry since
$\kappa H_n\le D_n+8\sum_b D_b+8\sqrt n<29D_n$.

Here is a direct probability bound under actual sampling. At date $t$ in dyad $b$, let $m,r$ be the actual and reference masses on the four outcomes and $L=r/m$. If the cutoff is positive both slopes vanish. Otherwise one outcome per player has mass proportional to $e^{-(|z|/D_b-1)_+}$ and the other has mass at least $\kappa$. Since $e^h-1\le2h$ for $0\le h\le1/4$, each marginal ratio differs from one by at most $\epsilon_b=2R/(\kappa D_b)$. Thus $\mathbb E_m L^2\le(1+\epsilon_b^2)^2\le e^{c_t}$ with $c_t=2\epsilon_b^2$. Set $C_t=\sum_{h=t}^{n-1}c_h$, so $C_s=8a(R/(\kappa\ell))^2$.

Initialize $z_s=(15/8)e^{-C_s}$ and multiply by the realized $L$ at each draw. With $B=64n$, the process
\[
 z_t\big(1-(v_t^2+4(n-t))/B\big)-z_t^2e^{C_t}/4
\]
has nonnegative conditional drift. Indeed $\mathbb E_m[L\Delta v]=0$, $\mathbb E_m[L(\Delta v)^2]\le4$, and the second moment bound pays for the last term. Its final value is at most $\mathbf1_{\{v_n^2\le B\}}$ since $z-z^2/4\le1$. Its initial value is at least $(15/16)^2e^{-C_s}$. Including the first test gives entry probability at least $(25/32)e^{-C_s}$. For even $i$ the intervals $[\sqrt s,n]$ eventually are disjoint. Iterating this conditional bound on every tail proves the claim.
\end{proof}

%% file: accelerated.tex
\section{A Count Program Attaining the Sharp Rate}\label{app:pulses}

During a correction write $x$ for the centered count used as the register and $y$ for the centered count to be corrected, the target. Their equilibrium probabilities $(r,r')$ are $(p,q)$ or $(q,p)$. The register player sees only $\widetilde y$, and the target player sees only $\widetilde x$. We specify the program in \eqref{eq:blind-baseline}. Its \emph{unrestricted} version uses just the program deviations everywhere.

\paragraph{Calendar.}
Put $\Lambda=\log\log(n+16)$ and $\lambda=\Lambda$ except when $j_i-i\le j<j_i$ for some $i$, where $\lambda=\sqrt\Lambda$. Set
\[
\begin{gathered}
 m=\lfloor c_m n^{1/8}/\sqrt\Lambda\rfloor,\quad k=2\pi/m,\quad u=\theta/m,\quad
 L=\lfloor m^2/40\rfloor,\quad D=\lceil A_Dm^3\rceil,\quad F_d=\lceil C_0d^2\rceil,\\
 M=\mu\sqrt n/\lambda,\qquad N=\lceil A_N\lambda^2\rceil,\qquad
 J=\lceil T_0 Dm/\theta^4\rceil,\qquad L_r=\lceil M/u\rceil .
\end{gathered}
\]
Here $D$ is a period, distinct from the baseline scale $D_n$. We choose $T_0$, then $0<\theta<1/4$, then $C_0,A_D,\mu,A_N,c_m$ in that order, independently of $R$. Divide the dyad at $n+\lfloor in/N\rfloor$, $0\le i\le N$. Each cycle corrects the row count, then the column count, and idles for the remaining draws.

Each correction starts with $F_D$ neutral draws, followed by $J$ packets and a read of length $L_r$. Each packet starts with $F_m$ neutral draws and has three phases of length $L$. Neutral and idle draws have zero program deviations. With $h(x)=\sin(2\pi x/D)$ and $S(y)=\max(-1,\min(1,y/M))$, the other deviations are
\[
\begin{array}{c|cc}
 &\text{register}&\text{target}\\\hline
 1 & u\cos(k\widetilde y)&u\cos(k\widetilde x)\\
 2 & 0 & u h(\widetilde x)\sin(k\widetilde x)\\
 3 & u S(\widetilde y)\cos(k\widetilde y)&0\\
 \text{read} &0&-u\cos(2\pi\widetilde x/D).
\end{array}
\]
Both players read the counts at the start of a round, before either draws. Disable the program for the whole dyad if $m<10$ (test first), $u>\kappa/2$, $D\notin[2m,\sqrt n]$, $M<m$, or one of the two inequalities below fails.
\[
 2(F_D+J(F_m+3L)+L_r)\le\lfloor n/N\rfloor,\qquad
 1000N(J+uD+L_r u/D)\le\sqrt n/\ell .
\]

\paragraph{Cost against any word.}
Consider $b$ draws within a phase ($d=m$) or read ($d=D$). The signed program function including $\chi$ has Lipschitz constant at most $20u/d$ by the product rule. Its primitive has oscillation at most $20ud$. Indeed $h(x)\sin(kx)$ is half a difference of cosines with angular frequencies $2\pi(1/m\pm1/D)\ge\pi/m$ since $D\ge2m$. Each cosine has primitive bounded by $d/\pi$, and integration by parts costs at most two units of variation for each of $\chi,S$. Taylor expansion along the true path and the error in the reading cost at most $20(1+R)(ud+bu/d)$ together. Since $um=\theta$ and $Lu/m\le\theta/40$, each nonzero packet phase costs at most $40(1+R)$. Each player has four such phases per packet index across the two corrections and one read per cycle. The enable test therefore gives $(1+R)\sqrt n/\ell$ even for a partial cycle. To price an interior fragment, freeze both the path and its reading at the left endpoint for all earlier dates in the dyad. The clock still runs, and the added increments vanish.

The duration is $O(m^6+Mm)=o(n/N)$ and $N(uD+L_r u/D)=o(\sqrt n)$. Also
\[
 NJ/\sqrt n=(A_N T_0 A_D c_m^4/\theta^4+o(1))(\lambda/\Lambda)^2 .
\]
Choose $0<c_m^4\le\theta^4/(2000\ell A_N T_0 A_D)$. Since $\lambda\le\Lambda$ eventually, the leading term in the cost test uses at most half the budget. The rounding and read costs use the remaining slack, so all tests hold eventually. Before a widening, $\lambda=\sqrt\Lambda$, $N=O(\Lambda)$ and eventually $m\ge\sqrt\Lambda$. Thus $J+uD+L_r u/D=O(m^4+\sqrt n/\Lambda^2)=O(\sqrt n/\Lambda^2)$. Even before the enable test, the cost bound is $O((1+R)\sqrt n/\Lambda)$, as needed in Lemma~\ref{lem:window}.

\paragraph{Exact returns before capture.}
Fix the error sequences. Almost surely, for every finite prefix there are arbitrarily late widenings $n$ at which both declarations equal equilibrium for the next $\lfloor\sqrt n\rfloor$ rounds. Indeed, take the openings in Lemma~\ref{lem:window} and intersect over the countably many prefixes on the same space of uniform draws. The first $F_D$ rounds are neutral and $F_D/\sqrt n\to\infty$. From an entering count pair, even arbitrary subsequent actions and reading errors of size at most $\sqrt n$ keep both readings within $48D_n/\kappa+2\sqrt n<K_*D_n$. Thus the baseline also vanishes. This argument controls the initial stretch. To keep the declarations close on all later dates we need the packet drift.

\subsection{The Mean of a Packet from Uniform Residues}\label{app:multidrift}

Work with unrestricted play and errors fixed in advance. Freeze $h,S$ at $\zeta=(h_0,S_0)\in[-1,1]^2$. We first start the active phases with independent uniform residues on their translated grids modulo $m$. We compute the mean displacement of the unwrapped counts. All estimates are uniform in the starting date and the frozen values.

\paragraph{One step on the translated grid.}
Write $c_x=\cos(kx)$ and $s_x=\sin(kx)$, with analogous notation in $y$. For a coordinate with equilibrium probability $a$, conditional expectation at probability $a+uf$ acts on test functions by $B_a+ufD_a$, where
\[
 B_a F(x)=(1-a)F(x-a)+aF(x+1-a),\qquad
 D_a F(x)=F(x+1-a)-F(x-a).
\]
On a product test multiply the two conditional expectations, evaluating both biases at the old state. Write $\alpha,\beta$ for the moduli of the multipliers of $B_r,B_{r'}$ on the first harmonic. For example $\alpha^2=1-4r(1-r)\sin^2(k/2)$. The centered step has mean zero, so its multiplier differs from $\alpha$ by $O(k^3)$ by Taylor expansion. Also $D_r s_x=kc_x+O(k^2)$ and $D_r c_x=-ks_x+O(k^2)$.

Starting from uniform residues, the density relative to uniform stays within $10u^2$ of one at every active date by the four incoming weights calculation in Appendix~\ref{app:corrector}. Thus any bounded test of uniform mean zero has expectation $O(u^2)$ times its supremum norm. This preliminary bound lets us keep just four product moments.

\paragraph{Creating the correlation.}
Put $\xi_m=\theta+(1+R)/m$. In phases one and two take $F,G$ independently from sine and cosine and track $\E[F(kx)G(ky)]$. The neutral term multiplies this moment by $\alpha\beta$ up to $O(k^3u^2)$, since each rotated product has uniform mean zero. Terms linear in $u$ also have uniform mean zero by averaging the difference in its own coordinate. They cost $O(uku^2)$. In phase one the quadratic term has expectation
\[
 u^2 k^2\left(\tfrac14\mathbf1_{\{F=G=\sin\}}+O(\xi_m)\right).
\]
Indeed each difference costs $k$, each shift changes the bias function by at most $kR$, and on every translated grid the averages of $c_x^2$ and $s_xc_x$ are $1/2$ and zero. The quadratic term vanishes in phase two.

Let $X_i,J_i$ denote $\E[s_xs_y]$ after $i$ steps of phases one and two, respectively. Since $u/k=\theta/(2\pi)$, the preceding errors are $O(u^2k^2\xi_m)$ per step. Thus $X_0=0$, $J_0=X_L$, and
\[
 X_{i+1}=\alpha\beta X_i+u^2 k^2/4+O(u^2k^2\xi_m),\qquad
 J_{i+1}=\alpha\beta J_i+O(u^2k^2\xi_m).
\]
Writing $G_i(a)=\sum_{j<i}a^j$ and $c_i=k^2G_i(\alpha\beta)$, we obtain $J_i=(\alpha\beta)^iu^2c_L/4+O(u^2\xi_m)$. The other three products stay $O(u^2\xi_m)$ throughout both phases.

\paragraph{Transferring the signal.}
For a single coordinate, both first moments start at zero. The neutral update rotates and contracts their vector. In phase one the forcing is $O(uku^2\xi_m)$: the opposite cosine times either first harmonic uses one of the three small products, and shifting that cosine by $ke$ adds at most $O(kR u^2)$ before multiplication by $uk$. The remainder in the difference is itself a first harmonic of size $O(k^2)$. Hence both marginal vectors have size $O(\theta u^2\xi_m)$ at all phase-one dates. The register evolves neutrally in phase two, so its small marginal also controls the early target displacement. For the target, even bounding the forcing by $O(uku^2)$ gives size $O(\theta u^2)$ through phase three. Thus the neutral phase error $O(k^3\theta u^2)$ is $O(uku^2\xi_m)$.

Write $Y_i,Z_i$ for $\E[c_y]$ in phases two and three. The negative sign comes from $D_{r'} c_y=-ks_y+O(k^2)$. With $Z_0=Y_L$ we have
\[
 Y_{i+1}=\beta Y_i-uh_0 kJ_i+O(uku^2\xi_m),\qquad
 Z_{i+1}=\beta Z_i+O(uku^2\xi_m).
\]
Thus $Y_L=-h_0u^3\gamma_m/2+O(\theta u^2\xi_m)$, where
$\gamma_m=c_L k\beta^{L-1}G_L(\alpha)/2$.
The register displacement in phase three has mean $uS_0\sum_{i<L}Z_i$ up to $O(Lu\theta u^2\xi_m)$ since the phase shift $O(kR)$ multiplies a first moment of size $O(\theta u^2)$. The earlier means in either coordinate have the same error bound by the small marginal estimates. The total mean is therefore
\begin{equation}\label{eq:uniform-drift}
 \frac{\theta^4}{m}\left[(-b_m h_0 S_0,0)+O_G(\xi_m)\right],\qquad
 b_m=\frac{\gamma_m}{2m^3}G_L(\beta).
\end{equation}
For every $m\ge10$, $10^{-6}\le b_m\le1$. Indeed $m^2/80\le L\le m^2/40$, $6/m\le k\le7/m$ and $\alpha,\beta\ge1-16/m^2$ by the half-angle formula. Bernoulli's inequality gives $\alpha^i,\beta^i\ge1/2$ for $i\le L$. Substitute $L/4\le G_L(\alpha\beta)\le L$ and $L/2\le G_L(\alpha),G_L(\beta)\le L$.

\subsection{A Backward Recursion for Arbitrary Starting Residues}\label{app:corrector}

\paragraph{Neutral mixing and the active density.}
Write $\varepsilon=\theta^2$. For $d=m,D$ take $C_0\ge9/(\kappa^2\varepsilon)$. To see why $F_d$ neutral rounds suffice, let $w_j$ be either coordinate law modulo $d$, with Bernoulli variance $v\ge\kappa^2$. Write $E_j=\sum w_j^2-1/d$ and $G_j=\sum_z(w_j(z)-w_j(z-1))^2$. Expanding a square gives $E_j-E_{j+1}=vG_j$. Applying the same identity to the differences shows that $G_j$ decreases. Telescoping along the circle and applying Cauchy--Schwarz gives
\[
 0\le E_j\le\|w_j-1/d\|_\infty\le\sqrt{dG_j}.
\]
Thus $E_{j+1}\le E_j/(1+vE_j/d)$ and $hvE_h\le d$. With $h=\lfloor F_d/2\rfloor$, summation gives $hvG_{F_d}\le E_h$. Hence the pointwise deviation is at most $d/(hv)\le\varepsilon/(3d)$. The product density differs from one by at most $\varepsilon$.

For the active rounds start instead from uniform residues and freeze the gates. At site $(x,y)$ the four incoming weights sum to
$1+(f(y)-f(y-1))(g(x)-g(x-1))$ in raw residue labels, where $f,g$ are the two probabilities. The defect is at most $(uk)^2$ in absolute value in phase one and zero thereafter. Thus a relative error $b\le1$ increases by at most $(1+b)(uk)^2$. Even charging all three phases gives $6L(uk)^2\le10u^2<1$, closing the induction. This same product of differences drives the converse in Lemma~\ref{lem:mixed-cost}.

\paragraph{Frozen gates.}
Label the translated grid by residues of the raw number of ones, absorbing the deterministic centering in the origin. Fix a gate $\zeta$ in packet $i$. Write $W$ for its neutral word and $V$ for its three active phases. Given $W=w$ and opening label $x$, the law of $V$ depends on $w$ only through $y=x+\#w\bmod m$, where $\#w$ counts ones in each coordinate. Indeed two lifts of $y$ differ by multiples of $m$. On a common active prefix these differences persist, so periodicity gives identical conditional probabilities at every round.

Let $N$ take $x$ to $y$, and let $A_i^\zeta$ and $b_i^\zeta$ give the terminal label law and mean unwrapped active displacement from $y$. For every test $f$ the packet transition and mean displacement satisfy
\[
 K_i^\zeta f=N(A_i^\zeta f),\qquad d_i^\zeta=N b_i^\zeta .
\]
The first identity conditions on $W$. The second adds the neutral displacement before averaging over $W$, where its mean vanishes. In particular no displacement is reduced modulo $m$. Let $\nu_i$ denote the uniform law on the starting grid pair, with $\nu_J$ on the final pair. Suppressing $\zeta$, define backwards
\[
 \psi_J=0,\qquad w_i=d_i+K_i\psi_{i+1},\qquad
 \mu_i=\nu_i w_i,\qquad \psi_i=w_i-\mu_i .
\]
Any two laws after the neutral draws have total variation at most $\varepsilon$. Thus $\operatorname{osc}(K_i f)\le\varepsilon\operatorname{osc}(f)$ and $\operatorname{osc}(d_i)\le6\varepsilon Lu$ componentwise, since the neutral displacement has mean zero and the subsequent sum of conditional biases is bounded by $3Lu$ in each coordinate. By centering and geometric summation $\|\psi_i\|_\infty\le 6\varepsilon Lu/(1-\varepsilon)\le12\varepsilon Lu$. The frozen density bound gives
\[
 |\mu_i-\nu_i d_i|
 =|(\nu_i K_i-\nu_{i+1})\psi_{i+1}|
 \le 10u^2(12\varepsilon Lu)\le 3\theta^5/m.
\]
Thus \eqref{eq:uniform-drift} holds also for $\mu_i$.

Uniformly in $J$ we have $\|\psi_i^\zeta-\psi_i^{\zeta'}\|_\infty\le C m|\zeta-\zeta'|$. Indeed for $v=|\zeta-\zeta'|$, the conditional Bernoulli parameters on a common path differ by at most $uv$ and lie in $[\kappa/2,1-\kappa/2]$. The chain rule and the Bernoulli chi-square bound give path relative entropy at most $C_G Lu^2v^2$, hence total variation at most $Cv$ by Pinsker's inequality. The sums of conditional biases differ by at most $3Luv$ on that path and are bounded by $3Lu$. Thus the displacement fields differ by at most $Cmv$. Subtracting the recursions and using the variation bound on $(K_i^\zeta-K_i^{\zeta'})\psi_{i+1}^{\zeta'}$ gives
\[
 o_i\le Cmv+\varepsilon o_{i+1},\qquad
 o_i=\operatorname{osc}(\psi_i^\zeta-\psi_i^{\zeta'}),\qquad o_J=0 .
\]
Both functions have zero $\nu_i$-mean, proving the claim.

\paragraph{Live gates.}
By periodicity, frozen transitions on residues and increments ignore the lift. Use the actual lift for live gates. Let $Z_i=(x_i,y_i)$ be the unrestricted counts at packet boundaries, $z_i$ their residues, $\zeta_i=(h(x_i),S(y_i))$, and $Y_i^*=Z_i+\psi_i^{\zeta_i}(z_i)$. Write $\E_i$ for expectation conditional on the history there and $\Delta Y_i^*=Y_{i+1}^*-Y_i^*$. Then
\begin{equation}\label{eq:corrected}
 \E_i\Delta Y_i^*=\mu_i^{\zeta_i}+O(m^2/D),\qquad
 \E_i|\Delta Y_i^*|^2\le C m^2,\qquad |\Delta Y_i^*|\le C m^2 .
\end{equation}
Partition each opening event by its finitely many count pairs. Fresh draws give the stated word law on each piece. Sum to get the conditional bounds.
For late dyads $M\ge D$ and $2R\le m$. At each intermediate draw the conditional root mean square displacement from the opening is $O(m)$ by martingale orthogonality over $O(m^2)$ draws and the predictable bound $3Lu$. This and the bounded corrector give both increment bounds. The live gates even at noisy inputs differ from $\zeta_i$ by $O(m/D)$ in conditional root mean square. Consequently the live path entropy relative to the frozen one is $O(Lu^2m^2/D^2)=O(m^2/D^2)$, and total variation is $O(m/D)$. Replacing the live predictable sum on the live path by the frozen sum costs $O(Lum/D)$ in expectation. Changing laws for that bounded sum and the next frozen corrector costs $O(m^2/D)$. Updating the next corrector's gates also costs $O(m^2/D)$ by its Lipschitz estimate. The frozen terms at $z_i$ sum to $d_i+K_i\psi_{i+1}-\psi_i=\mu_i$. The constants in \eqref{eq:corrected} may depend on $G,\theta,C_0$ and are independent of $A_D$.

In \eqref{eq:uniform-drift}, \texttt{Reg31.defects} certifies multiplier $10^9$ for the four recurrence errors, initial marginal and displacement remainder. Summation doubles it (\texttt{frozen\_sign30}, composed in \texttt{Defects31.lean}). For the sign test let $v=h(x_i)S(y_i)$ and $a_0=\theta^4/m$. For $m\ge1000$ the corrected register drift differs from $-b_ma_0v$ by at most $2\cdot10^9a_0\xi_m+3\theta^5/m+K_1 m^2/D$ with $K_1=K_1(\kappa,\theta,C_0)\ge0$. If $10^{10}\theta\le\tau$, $1+R\le\theta m$ and $2K_1m^3\le\tau\theta^4D$, then $\xi_m\le2\theta$. Dividing by $a_0$ bounds the error by $(4\cdot10^9+3)\theta+\tau/2<\tau$. Hence $v\,\E_i\Delta Y_{i,x}^*\le-a_0v^2/(2\cdot10^6)$ for $|v|\ge2\cdot10^6\tau$. For the target it suffices to bound the frozen uniform mean by $3L(10u^3)\le\theta^3/m$ using the density estimate and zero uniform bias.

\subsection{Reading the Register and Keeping Both Counts Inside}\label{app:pulsetransfer}

\paragraph{The register at the end of preparation.}
Test both targets with their cycle-opening signs $\sigma$ (positive at zero), even near zero. Divide the register by $D$ and subtract $0$ for $\sigma=1$ or $1/2$ for $\sigma=-1$, choosing the integer translate so the initial value $z'_0$ after the $F_D$ draws lies in $[-1/2,1/2]$. Keep this translate fixed, even across a period boundary. Put
\[
 \delta=10^{-6},\quad \iota=10^{-6}\sin(\pi\delta)>0,\qquad
 T_0=2/\iota,\quad \eta=\theta^4/(mD),
\]
for either order. Conditional on the correction opening, $\Prb(|z'_0|>1/2-\delta)\le4\delta+4/D$ by the initial density bound.

Write $\mathcal F_i$ for the history just before packet $i$ and $I_i$ for the corrected register increment in \eqref{eq:corrected}. Set $\mathcal M_j=\sum_{i<j}(I_i-\E[I_i\mid\mathcal F_i])$. Keep the full counts for the gates. At a fixed gate, changing a lift by a multiple of $m$ preserves the frozen kernel and drift. Hence the closing corrector cancels with the next opening term. For every $j\le J$ with $S(y_i)=\sigma$ for all $i<j$, summing that equation gives
\[
 z'_j=z'_0-\eta\sum_{i<j} b_m\sin(2\pi z'_i)+e'_j,\qquad
 |e'_j|\le \frac{|\mathcal M_j|}{D}
   +C m/D+j\eta\tau.
\]
Here $e'_0=0$. The endpoint correctors cost $O(m/D)$. Take $\tau=\delta/[16(T_0+1)]$, so $J\eta\tau\le\delta/16$ eventually. Choose $10^{10}\theta\le\tau$, then $C_0$ as above and $A_D\ge 2K_1/(\tau\theta^4)$. The sign test now bounds each drift error by $\eta\tau$ after division by $D$, once $1+R\le\theta m$. Take $V=Cm^2\ge\E_i I_i^2$ and enlarge $A_D$ for the last inequality. Stopping $\mathcal M_j^2+(J-j)V$ at the first crossing or $J$ gives, conditional on the preparation start,
\[
 \Prb\!\left(\max_{j\le J}|\mathcal M_j|>\delta D/16\right)
 \le \frac{256JV}{\delta^2D^2}\le C_{G,T_0,\theta,C_0}/(\delta^2 A_D)\le10^{-5}.
\]
The bound holds for every opening history. We check saturation only after bounding this probability.

If both tests pass, $|e'_j|\le\delta/4$ at late dates as long as the displayed recursion holds. Put $v_j=z'_j-e'_j$. For $\delta\le|v_j|\le1/2-\delta$, the next step of $v$ points inward and has size between $\iota\eta$ and $b_m\eta<\delta$, since $z'_j$ stays at least $3\delta/4$ from zero and the two endpoints. From $|v_j|<\delta$ the next value has magnitude below $2\delta$. Hence the interval of radius $1/2-\delta$ is invariant, and so is the interval of radius $2\delta$. If saturation holds throughout, $J\iota\eta\ge2$ ensures $|z'_J|\le3\delta$.

\paragraph{Matching the local calculations to the draws.}
Let $a$ be a cycle opening and $C=F_D+J(F_m+3L)+L_r$. Corrections begin at $b=a$ and $b=a+C$. In each, packet $j$ starts at $b+F_D+j(F_m+3L)$ for $0\le j<J$, and the read starts at the same expression with $j=J$. The idle interval starts at $a+2C$. All intervals are closed on the left and open on the right.

Order local coordinates as (register, target). Use the register's private uniform for its draw and the target's uniform for its draw. The error in the register reading belongs to the target player, and conversely. At each draw both thresholds use the counts immediately before that draw. If the two descriptions agree at its start, these thresholds agree coordinate by coordinate, so the same uniforms give the same bits and centered increments. Induction through the wash and every packet identifies all packet openings and the register at the read. The second correction uses the updated counts. Only the sign used to test saturation refers back to the cycle opening. During the idle interval the two thresholds equal their equilibrium values, so the same identity holds through the next cycle boundary.

\paragraph{Motion on the target scale.}
Start an unrestricted copy at each actual cycle opening with the same fresh private uniforms and prescribed errors. In its two corrections, let $E$ require on every prefix that each coordinate's displacement, less its predictable displacement in its own target read, has magnitude at most $M/4$. Also require each register to move by at most $D/128$ throughout its read relative to its position at read start.

The failures of $E$ are summable over all cycles. Indeed in each preparation the packet means in \eqref{eq:corrected} sum in absolute value to $O(J/m)=O(D)=o(M)$, the endpoint correctors cost $O(m)$ and within-packet motion is $O(m^2)=o(M)$. Maximal Azuma at packet boundaries, using jumps bounded by $Cm^2$, bounds the probability of a centered sum exceeding $M/100$ in absolute value by
\[
 2\exp[-c M^2/(Jm^4)]\le 2\exp[-c'\Lambda^2],
\]
since $J=O(m^4)$, $m^8=O(n/\Lambda^4)$ and $\lambda\le\Lambda$. For each initial neutral stretch and each read, use the same threshold for single-draw martingale sums, with exponents $cM^2/F_D$ and $cM^2/L_r$. For a register during its read also use exponent $cD^2/L_r$. These last three exponents grow polynomially up to logarithms. Taking unions over the two corrections and $N=O(\Lambda^2)$ cycles gives summability in $j$ since $\Lambda=\log j+O(1)$. Each bound is conditional at the respective start.

On $E$ each coordinate moves by at most $M/4+M+u$ before idling. Thus a target initially beyond $3M$ keeps its sign and stays beyond $M$, justifying saturation throughout its preparation. If its two tests pass, the observed register during its read stays within $(3\delta+1/128)D+R<D/32$ of the desired grid. The target's inward bias is at least $3u/4$, so the target finishes the two corrections at least $M/2$ closer to zero. A target starting within $3M$ finishes within $5M$ regardless of the tests.

\paragraph{Failed tests and idle noise.}
Call a cycle bad if either test fails in either correction, even for a near target. At each opening use the sign fixed at cycle start. Conditioning first at the second correction and then at cycle start bounds the probability of a bad cycle by $2(4\delta+4/D+10^{-5})\le10^{-4}$ for $D\ge200000$, without conditioning on $E$. Let $U$ be the largest absolute displacement of either coordinate on any idle prefix divided by $M$. Even conditional on the whole active part,
\[
 \Prb(U>x)\le4\exp(-c x^2 M^2N/n)\le4\exp(-c x^2\mu^2 A_N)
\]
by maximal Azuma over at most $2n/N$ neutral draws. Choose $0<\mu<1/160$, then $A_N$ with $\mu^2 A_N\ge 16\cdot10^6$ large enough that integration gives $\E[e^U\mid\text{active history}]\le1.01$. Finally choose $c_m$ for the cost test above.

In cycle $i$ put $V_i=U_i+(5/2)\mathbf1_{\mathrm{bad},i}-1/2$. Its conditional exponential moment at opening is at most
$1.01e^{-1/2}[1+10^{-4}(e^{5/2}-1)]<e^{-1/4}$.
On $E$, the unrestricted radius (maximum absolute centered count) obeys
\[
 H_{\rm end}\le\max\{6M,H_{\rm start}\}+M V_i,\qquad
 H_{\rm peak}\le H_{\rm start}+3M+M V_i .
\]
Indeed a bad cycle before idling can increase the radius by at most $2M$, and a good cycle ends its corrections within $\max\{5M,H_{\rm start}-M/2\}$.

Include all past uniforms in the filtration. Each comparison starts at the actual counts, even after an earlier disagreement. For each starting cycle $a$, the products $\exp(\sum_{i=a}^b(V_i+1/4))$ form a nonnegative supermartingale starting at one. Markov's inequality at each endpoint and a union over intervals bound the probability that any interval of length $l$ has sum above $10\lambda-l/4$ by $N^2e^{-10\lambda}$. This is summable in $j$ on ordinary dyads. On the $i$ exceptional dyads preceding $j_i=2^i$ we have $\Lambda\asymp i$, giving a summable bound $C i^3 e^{-c\sqrt i}$ per group.

\paragraph{Permanent agreement.}
By Borel--Cantelli, almost surely on all late dyads both $E$ in every cycle and the interval bounds hold. Iterating the endpoint bound from the opening or the last use of the floor $6M$ gives
\[
 H_{\rm peak}\le H_n+(9+10\lambda)M,\qquad
 H_{2n}\le\max\{H_n+(10\lambda-N/4)M,(6+10\lambda)M\}.
\]
These estimates apply while the copies agree with play. The peak bound includes the current unrestricted cycle through a possible first discrepancy, by combining its peak estimate with the completed cycles in the same interval.

Choose a successful widening from Lemma~\ref{lem:window} after these exceptions. Its opening has radius at most $48D_n/\kappa$. For $\lambda\ge9$ the peak allowance $(9+10\lambda)M$ is at most $11\mu\sqrt n$, so even adding $R$ the peak is below $K_*D_n/2$. Equation~\eqref{eq:blind-baseline} and the common uniforms therefore imply agreement throughout. Since $NM/\sqrt n\to\infty$, the endpoint is within $(6+10\lambda)M\le11\mu\sqrt n$. On the next dyad the previous endpoint plus the new allowance and $R$ is below $D_{2n}/2$. The same argument iterates regardless of changes in $\lambda$. Thus every late declaration has deviation at most $u=O_{G,\ell,R}(t^{-1/8}\sqrt{\log\log t})$, proving the upper bound.

\paragraph{A necessary condition for signaling.}
Since $\sin x\le x$ for $x\ge0$, we have $T_0>6.3\cdot10^{11}$ and $\theta<10^{-29}$. The choice of $\mu,A_N$ and $\Lambda\ge1$ gives $N\ge A_N>4\cdot10^{11}$. On an enabled dyad, $m\ge10$ and $D\ge2m$, so $\sqrt n\ge1000\ell NJ\ge2000NT_0m^2/\theta^4>5\cdot10^{144}$. Thus $n>10^{289}$ is necessary for this construction. The test need not pass immediately above this threshold.

\paragraph{Count concentration at deterministic dates.}\label{app:separation}
Fix the game and bounded offsets. Write $M_n$ for the correction size. For a deterministic cycle index $b$ and $z\ge0$, the conditional exponential estimate gives
\[
 \Prb\left(\max_{a\le b}\sum_{i=a}^b V_i>z\right)
 \le e^{-z}\sum_{l\ge1}e^{-l/4}.
\]
On the entire dyad the sum exceeds $-N/8$ with probability at most $e^{-N/8}$. These are unconditional bounds for copies started afresh at actual openings. The event of agreement and valid cycle inequalities on two consecutive dyads has probability tending to one. Also $H_n=O(\sqrt n)$ eventually almost surely by permanent agreement. In the endpoint iteration the initial term $H_n+M_n\sum_{i=1}^N V_i$ is thus negative with probability tending to one since $NM_n/\sqrt n\to\infty$. The terms after the last use of the floor are bounded by the suffix estimate. Hence $H_{2n}=O_{\Prb}(M_n)$. Applying the same suffix estimate up to the cycle containing a deterministic $t\in[n,2n)$, including its peak, gives
\[
 H_t=O_{\Prb}(M_{n/2}+M_n)=o_{\Prb}(\sqrt t).
\]
For either coordinate the independent sum with the same one-round marginals has maximal atom $O_G(t^{-1/2})$ by the Fourier argument in Section~\ref{sec:discussion}. A band of radius $\epsilon\sqrt t$ about equilibrium therefore has actual mass tending to one and independent mass at most $O_G(\epsilon)+o(1)$. Letting $\epsilon\downarrow0$ proves the total variation claim.

%% file: counting.tex
\section{Two Estimates for the Converse}\label{app:sensitivity}
\subsection{Counting Excursions at Separated Dates}
\begin{lemma}[Counting violations]\label{lem:repeated}
Suppose the wealth $W$ has martingale increments of modulus at most two after a prescribed history of length $s$. Let $b_j\in[2^j,2^{j+1})$ be deterministic opening dates. Suppose $E_j\in\mathcal F_{b_{j+1}}$ and
\[
 \Prb(E_j\mid\mathcal F_{b_j})\ge w_j\mathbf1_{G_j},
 \quad G_j=\{W_{b_j}\le16\sqrt{2^j}\},\quad 0\le w_j\le1
\]
with deterministic weights. For any finite consecutive range $I$ starting late enough that $s\le b_{\min I}$ and $|W_s|\le\sqrt{2^{\min I}}$, write $V=\sum_{j\in I}w_j$. Then
\[
 \Prb\left(\sum_{j\in I}\mathbf1_{E_j}\le V/32\right)\le 2e^{-V/32}.
\]
\end{lemma}
\begin{proof}
Set $Z_i=|W_{b_i}-W_{b_{i-1}}|/\sqrt{2^i}$, taking the preceding date for the first increment to be $s$. Conditional on the past at that preceding date, Hoeffding's bound gives $\E e^{vZ_i}\le 2e^{4v^2}$ for $v\ge0$, using both signs and at most $2^{i+1}$ increments. Put $r_i=\sum_{j\in I:j\ge i}w_j2^{-(j-i)/2}$. Then $r_i\le 7/2$ and $\sum r_i\le7V/2$. By conditional Jensen with power $2r_i/7$ applied at $v=7/16$,
\[
 \E\exp\left(\sum_{i\in I}r_iZ_i/8\right)
 \le \exp\big((\log 2+49/64)V\big).
\]
Indeed each factor has conditional mean at most $(2e^{49/64})^{2r_i/7}$, so we can integrate backwards. If the weight of good openings is below $V/8$, the triangle inequality gives
\[
 \sum_{i\in I} r_i Z_i
 \ge \sum_{j\in I}w_j |W_{b_j}|/\sqrt{2^j}-V\ge13V .
\]
This costs at most $e^{-V/8}$ by Markov's inequality. On the other hand,
\[
 \E\exp\left(\sum_{j\in I}(w_j\mathbf1_{G_j}/2-\mathbf1_{E_j})\right)\le1
\]
by conditioning at each opening, since $1-e^{-1}>1/2$. If the weight of good openings is at least $V/8$ but the event count is at most $V/32$, the exponent is at least $V/32$. Adding the two bounds proves the lemma.
\end{proof}

%% file: roughness.tex
\subsection{How Many Large Changes Can One Player Afford?}\label{app:weak}
The next estimate uses only one player's wordwise guarantee. It counts large differences over all dates and all central counts together. This is useful even when the player switches between very different tables at consecutive dates. It is Step~1 of Section~\ref{sec:speed}; here $\theta$ is the equilibrium probability of the opposing action.

\begin{theorem}[Counting large differences]\label{th:weak}
Write the normalized gain as $\sigma u_t(k)(i-\theta)$ at opposing count $k$ and next bit $i$, where $0<\theta<1$ and $\sigma=\pm1$, $|u_t(k)|\le1$. Suppose wordwise regret is bounded by $C\sqrt T$ for every horizon. Fix $A>0$. For all sufficiently large $n$, $1\le d\le A\sqrt n$ and $z>0$,
\[
 \#\{(t,k): n\le t<2n,\ |k-\theta t|\le A\sqrt n,\
       |u_t(k+d)-u_t(k)|>z\}\le C_A nd/z .
\]
The constants depend only on $A,C,\theta$. For large $n$ both counts are legal, whether visited or not.
\end{theorem}

\paragraph{What regret controls.}
Let $V_t(k)$ be the minimum cumulative gain over words ending at count $k$. Define
\[
 d_t^i(k)=V_t(k)+\sigma u_t(k)(i-\theta)-V_{t+1}(k+i)\ge0,\qquad
 D_t=(1-\theta)d_t^0+\theta d_t^1 .
\]
Write $Tf(k)=f(k+1)$, $\partial=T-I$ and $A_\theta=(1-\theta)I+\theta T$. Then
\[
 V_t=A_\theta V_{t+1}+D_t,\qquad
 \sigma u_t=\partial V_{t+1}+d_t^1-d_t^0 .
\]
Under independent Bernoulli$(\theta)$ bits, with count $K_t$, expected gain is zero. Since the comparator is nonnegative, $V_t\ge-C\sqrt t$ and $\E V_t(K_t)\le0$. Telescoping from zero gives
\[
 \E|V_t(K_t)|\le2C\sqrt t,\qquad
 \sum_{t<2n}\E D_t(K_t)=-\E V_{2n}(K_{2n})\le C\sqrt{2n}.
\]
On any fixed band $|k-t\theta|\le B\sqrt n$ for $n\le t\le2n$, each binomial atom is at least $c_B/\sqrt n$ by the adjacent probability ratio. Indeed at least half the mass lies within $2\sqrt n$ of the mean by Chebyshev. From a largest atom there, each of $O_B(\sqrt n)$ moves to any tested site retains a factor at least $1-O_{\theta,B}(n^{-1/2})$. Thus on this band $\sum_k|V_t(k)|=O(n)$ at each date and $\sum_{t,k}(d_t^0+d_t^1)=O(n)$ up to date $2n-1$.

Let $\chi_t(k)=\chi((k-\theta t)/\sqrt n)$ for a compactly supported $C^{1,1}$ cutoff equal to one on $[-2A-2,2A+2]$. Set $U_t=\chi_t V_t$, extended by zero. Put $f_{2n}=U_{2n}$, $f_t=U_t-A_\theta U_{t+1}$ for $n\le t<2n$ and zero elsewhere. We claim $\sum_{t,k}|f_t(k)|=O(n)$. Indeed
\[
 f_t=\chi_t D_t+(\chi_t-A_\theta\chi_{t+1})V_{t+1}
       +\theta(\chi_t-T\chi_{t+1})\partial V_{t+1}.
\]
The two coefficients after the first term are $O(1/n)$ and $O(1/\sqrt n)$ by Taylor expansion about the centered input. The first-order shifts in the former cancel. On a fixed band containing the supports, $|\partial V_{t+1}|\le1+d_t^0+d_t^1$. The preceding bounds and the $O(n^{3/2})$ sites give the claim.

\begin{lemma}[Discrete heat estimate]\label{lem:weakheat}
For any finitely supported $f$ on $\Z^2$ define
\[
 (\mathcal T_d f)_t=\sum_{s>t}(T^d-I)\partial A_\theta^{s-t-1}f_s.
\]
For each integer $d\ge1$ and $z>0$ this operator satisfies
\begin{equation}\label{eq:weakheat}
 \#\{|\mathcal T_d f|>z\}\le C_\theta d\|f\|_1/z .
\end{equation}
\end{lemma}
\begin{proof}
The proof has three parts: an $\ell^2$ bound from an energy identity, a kernel estimate \eqref{eq:hor} on parabolic rectangles, and a Calder\'on--Zygmund decomposition that combines them.

Put $v=\theta(1-\theta)$ and solve $U_t=A_\theta U_{t+1}+f_t$ backwards from zero beyond the support. Set $g=\partial U_{t+1}$. Since $\|A_\theta g\|_2^2=\|g\|_2^2-v\|\partial g\|_2^2$, expanding $\|A_\theta g+\partial f_t\|_2^2$ gives
\[
 2v\|\partial U_t\|_2^2+v^2\|\partial g\|_2^2
 \le 2v\|g\|_2^2+6\|f_t\|_2^2.
\]
Indeed summation by parts bounds the cross term before scaling by $2\|\partial g\|_2\|f_t\|_2$, and $v\le1/4$. Sum from any finite starting date, drop the nonnegative initial energy, then send that date to $-\infty$. Telescoping $d$ shifts gives $\|\mathcal T_d\|_{2\to2}\le3d/v$.

We adapt the decomposition of \citet{calderon1952existence} to a parabolic lattice. Use coordinates $(s,k-\lfloor\theta s\rfloor)$ for inputs and the same change for outputs. Partition this lattice into nested dyadic rectangles with time length $r^2$ and space length $r$, $r=1,2,4,\ldots$. For each rectangle $B$ let $B^*$ expand the two intervals on each side by ten times their respective lengths. Write $K(z,w)$ for the kernel in these coordinates. We claim
\begin{equation}\label{eq:hor}
 \sum_{z\notin B^*}|K(z,w)-K(z,w')|\le C_\theta d\qquad(w,w'\in B).
\end{equation}
For $j=1,2,3$, a bounded spatial test $F$ satisfies
\begin{equation}\label{eq:heat-moment}
 [v(h+1)]^j|\partial^j A_\theta^h F|^2\le j^j A_\theta^{h+j}(F^2).
\end{equation}
For $j=1$ telescope $A_\theta(F^2)-(A_\theta F)^2=v(\partial F)^2$ over $h+1$ steps. Each term dominates $v|\partial A_\theta^hF|^2$ by Jensen. Split $h$ as evenly as possible into $j$ parts and iterate. For a column $g=\partial^j A_\theta^h\mathbf1_{\{b\}}$ use $F(u)=\operatorname{sgn}g(b-u)$ at zero. This bounds $\|g\|_1$ by $O_\theta((1+h)^{-j/2})$.

Inside the expanded time interval each contributing lag $h=s-t-1$ lies between $0$ and $12r^2$ inclusive. If $d\ge r$, summing two first-difference bounds costs $O_\theta(r)$. Otherwise use $d$ translates of the second difference. Outside the expanded space interval each reflected sign test is supported at distance at least $r$ from $(h+2)\theta$: the translation costs at most $r$, and the floors and lag adjustment at most two. Thus the right side of \eqref{eq:heat-moment} for $j=2$ is $O((h+2)v/r^2)$ by Chebyshev. Summing $O_\theta(d/(r\sqrt{1+h}))$ over these lags costs $O_\theta(d)$.

For earlier output times both lags exceed $r^2$. At the same source time a spatial change by at most $r$ costs $O_\theta(dr(1+h)^{-3/2})$ in $\ell^1$ using a third difference. For a time shift $a\le r^2$, keep the centered source coordinate fixed and take $h$ to be the shorter lag. In raw coordinates the longer kernel is a mixture of translates of the shorter by $Z=\lfloor\theta(s+a)\rfloor-\lfloor\theta s\rfloor-\mathrm{Bin}(a,\theta)$, with $s$ the earlier source date. Here $\E |Z|\le 1+\sqrt a\le 1+r$, by the variance bound. Each unit translation costs $O_\theta(d(1+h)^{-3/2})$ by the same third-difference estimate. Summing over $h\ge r^2$ gives $O_\theta(d)$. Later output times give zero. This proves \eqref{eq:hor}.

Finally cap the dyadic grid at scale $r=2^M$ with $8^M\ge d\|f\|_1/z$ (so top-scale boxes have average at most $z/d$) and choose maximal rectangles below it with average $|f|$ above $z/d$. They are disjoint, their total size is at most $d\|f\|_1/z$, and their averages are at most $8z/d$ by the parent test. Replace $f$ by its signed average on each selected rectangle, leaving it unchanged elsewhere. The resulting function has squared $\ell^2$ norm at most $8z\|f\|_1/d$, so the $\ell^2$ estimate controls its contribution above $z/2$. Each remaining piece has zero sum on its rectangle. Subtract the kernel at one point of that rectangle and use \eqref{eq:hor}. Outside the union of the expanded rectangles the total absolute sum of the images of the pieces is at most $2C_\theta d\|f\|_1$. Counting also the expanded rectangles proves \eqref{eq:weakheat}.
\end{proof}

\paragraph{Conclusion of Theorem~\ref{th:weak}.}
For the dates of interest $U_{t+1}=\sum_{s>t}A_\theta^{s-t-1}f_s$. Take a difference at lag $d$ in $\sigma u_t=\partial V_{t+1}+d_t^1-d_t^0$. On the tested band the potential term is $\mathcal T_d f$ and the two slack differences have total absolute sum $O(n)$. Apply Lemma~\ref{lem:weakheat} to the first term at threshold $z/2$ and Markov's inequality to the remainder. \hfill$\square$

%% file: speed.tex
\section{The Sharp Obstruction on Exact Counts}\label{app:eighth}
\begin{theorem}[Universal speed obstruction]\label{th:universal-eighth}
For the exact-count model of Theorem~\ref{th:speed} with regret constant $C$, the almost-sure lower bound there holds with $c=c(C,p,q)>0$ after any prescribed history. The exceptional set may depend on that history and the tables.
\end{theorem}
\paragraph{Roadmap and order of constants.}
The proof follows the four steps of Section~\ref{sec:speed}. Theorem~\ref{th:weak} turns wordwise regret into the fourth-moment bound \eqref{eq:fourth-lag} for clipped and periodized responses. Lemma~\ref{lem:mixed-cost} builds a comparison kernel whose cost is $C\sqrt n\,k^2$. Lemma~\ref{lem:escapelevel} converts this cost into an exit probability $e^{-C_5k}$ from moving sets. Appendix~\ref{app:exit} compares exit with violations and applies Lemma~\ref{lem:repeated}. Constants are fixed in this order: $C,p,q$; then $B$, $K$ and the period multiplier $L_0$; then the constant of Theorem~\ref{th:weak} for aperture $L_0+2$ and that of Lemma~\ref{lem:mixed-cost}; then $k_0$ and $C_5$ from Lemma~\ref{lem:escapelevel}; then $c_0$ and $c_*$. None depends on the tables or on the prescribed history.

\begin{center}\small\renewcommand{\arraystretch}{1.15}\setlength{\tabcolsep}{3pt}
\begin{tabular}{@{}>{\raggedright\arraybackslash}p{.15\linewidth}>{\raggedright\arraybackslash}p{.21\linewidth}>{\raggedright\arraybackslash}p{.22\linewidth}>{\raggedright\arraybackslash}p{.17\linewidth}>{\raggedright\arraybackslash}p{.19\linewidth}@{}}
\toprule
Step & Input & Quantitative output & Why no $\log n$ loss & Lean~4 modules\\\midrule
1.\ Thm.~\ref{th:weak} + \eqref{eq:fourth-lag} & Wordwise regret $\le C\sqrt T$, clip $a=n^{-1/8}\sqrt k$ & $\sum_{t,z}|T^d u_t-u_t|^4\le Cna^3|d|$ & Weak-$(1,1)$ potential; parabolic CZ on $\Z^2$ & \texttt{Join30}, \texttt{Lower29Lags}\\
2.\ Lem.~\ref{lem:mixed-cost} & Clipped product $K_t$ on $N=P^2\asymp n$ torus & Mass-transport $Q_t$ ($m_t\in[\tfrac12,\tfrac32]$), $\sum_t J_t\le C\sqrt n\,k^2$ & Dyadic scale split + $\min(h^{-3/4},b^2h^{-7/4})$ & \texttt{MixedNormCost}, \texttt{Comparison27}\\
3.\ Lem.~\ref{lem:escapelevel} & $\sum_t J_t\le CPk^2$, moving sets $|S_t|\le N/2$ & Exit probability $\ge e^{-C_5 k}$ from any opening law & Quadratic Huber energy + level raising & \texttt{Level27Exit}, \texttt{EscapeFourEdge38}\\
4.\ Thm.~\ref{th:universal-eighth} / Cor.~\ref{cor:jointvariation} & Wealth guard $W_n\le16\sqrt n$ ($k=c_*^2\log(j+2)$ or $k_0$) & Block hazard $\ge\tfrac12 e^{-C_5 k}$, $\sum_j(j+2)^{-1/2}=\infty$ & Backward MGF tree comparison & \texttt{Limsup31}, \texttt{JointVariation38}\\
\bottomrule
\end{tabular}
\end{center}
\paragraph{Setup.}
In this proof upper-bound constants may change from line to line. They depend only on $C,p,q$ and fixed apertures. Norms
without a probability measure use counting measure. Write
$\gamma=\min(p,1-p,q,1-q)$, $x_t=X_t-tp$, $y_t=Y_t-tq$, and
\[
 \Delta W_{t+1}=(F_t(Y_t)-p)(J_{t+1}-q)
              -(G_t(X_t)-q)(I_{t+1}-p).
\]
The two regret identities imply, on every pair of words,
\begin{equation}\label{eq:eighth-wealth}
 \gamma\max(|x_t|,|y_t|)\le 2C\sqrt t+W_t.
\end{equation}
After a prescribed prefix, $W$ has martingale increments bounded by two.

\paragraph{A regret bound for every spatial lag.}
Fix $n=2^j$, $R=\sqrt n$, $B=(2\sqrt2 C+17)/\gamma$, and $K=B+2$.
Choose once and for all
$L_0=16(B+4)>\max\{8(K+2),\sqrt{24}(2B+1)\}$ and set $P=\lceil L_0R\rceil$.
Use a full period of legal counts. For $\theta=q,p$ respectively, take the $P$ consecutive integers starting at $\lfloor\theta t\rfloor-\lfloor(P-1)/2\rfloor$. For large $n$ these intervals lie inside $[0,t]$ and contain every count within $B\sqrt n$ of its center. Clip $F_t-p,G_t-q$ there to $[-a,a]$ and extend periodically to give $f_t,g_t$. The residue of a count always refers to the count itself, even as the interval moves.

Write $N=P^2\asymp n$, $a=n^{-1/8}\sqrt k$, $1\le k\le n^{1/8}$ and $Tu(z)=u(z-1)$. For either field $u=f,g$ and any integer $d$,
\begin{equation}\label{eq:fourth-lag}
 \sum_{t,z}|T^du_t(z)-u_t(z)|^4\le C n a^3 |d|.
\end{equation}
For $1\le d\le P$, at most $d$ pairs per date cross the cut. They contribute at most $nd(2a)^4$. The remaining pairs are actual count pairs in the band of Theorem~\ref{th:weak} with aperture $L_0+2$. Clipping contracts differences, so their contribution is bounded by $\int_0^{2a}4z^3(Cnd/z)\,dz$. For $d>P$ use $nP(2a)^4$, and for negative lags translate the sum. Spatial $\ell^p$ norms use counting measure and $L^p$ norms use uniform probability on the $N$ sites.

\subsection{A Comparison That Charges Simultaneous Changes}
Let $K_t$ have independent increments with probabilities $p+f_t(y),q+g_t(x)$. The neutral kernel $K^0$ has probabilities $p,q$ and forward mass operator $A=A_x A_y$, where $A_x=(1-p)I+pT_x$, $A_y=(1-q)I+qT_y$. Write $D_i=T_i-I$. The four incoming edges of $K_t$ sum to $1+D_xD_y(f_tg_t)$.

\begin{lemma}[Mixed norm estimate]\label{lem:mixed-cost}
There are kernels $Q_t$ on the same four increments and weights $m_t$ such that $m_t Q_t=m_{t+1}$, $\sum m_t=N$ and $1/2\le m_t\le 3/2$. All four probabilities of either kernel are bounded below by a fixed positive constant. With
\[
 j_t(z)=\sum_{z'}|K_t(z,z')-Q_t(z,z')|^2,\qquad J_t=\|j_t\|_{\ell^2},
\]
we have $\sum_{t=n}^{2n-1}J_t\le Cna^4=C\sqrt n\, k^2$.
\end{lemma}
\begin{proof}
Use the norm $\|U\|_{2,4}=(\sum_t\|U_t\|_{\ell^4}^2)^{1/2}$. For a separated product $l_t(y)r_t(x)$ it is at most
$\|l\|_{\ell^4(t,y)}\|r\|_{\ell^4(t,x)}$ by Cauchy--Schwarz in time.
Work at sufficiently large $n$ so $a\le\gamma/2$, $a^2\log n=o(1)$ and $1\le\lfloor1/a\rfloor<P$. For $b=\lfloor1/a\rfloor$ let $S_d=d^{-1}\sum_{i=0}^{d-1}T^i$ along the relevant coordinate. Leave the product of the two remainders
\[
 U_t=(f_t-S_b f_t)(g_t-S_b g_t)
\]
to the neutral heat operator. We first correct the rest by a signed array $H_t$ on the four edges with zero row sums and incoming sum $-D_xD_y(f_tg_t-U_t)$.

\paragraph{Terms with at least one average.}
Suppress $t$. Separate $fg-U$ into
\[
 S_b f(g-S_b g)+(f-S_b f)S_b g+S_b f S_b g.
\]
Starting at $d=b$, take $e=\min(2d,P)$ and write
\[
 S_d f S_d g-S_e f S_e g=(S_d f-S_e f)S_d g+S_e f(S_d g-S_e g).
\]
Repeat with $d=e$ until $P$. The remaining product is constant in space. For each term $l(y)r(x)$, when $r$ is the average, add $-lD_xr$ to edge $01$ and the opposite to $00$. When $l$ is the average, add $-rD_y l$ to $10$ and the opposite to $00$. Taking incoming sums gives exactly the specified differences.

The difference factor has space-time $\ell^4$ norm at most $C(na^3d)^{1/4}$ by \eqref{eq:fourth-lag} and averaging. The differentiated average costs at most $C(na^3d)^{1/4}/d$ since $DS_d=(T^d-I)/d$ and $d\le e\le2d$. Thus each term costs at most $C(na^3/d)^{1/2}$ in $\|\cdot\|_{2,4}$ and $Ca^2/d$ pointwise. Summing the geometric series gives
\[
 \|H\|_{2,4}\le C\sqrt n\,a^2,\qquad \|H\|_\infty\le Ca^2/b.
\]
The weaker pointwise bound $O((1+\log P)a^2)$ from counting terms also suffices for positivity.

\paragraph{The remaining product.}
Define $w_n=0$, $w_{t+1}=Aw_t+D_xD_yU_t$. The one-dimensional bound below gives $\|D_xD_y A^h\|_{\infty\to\infty}\le C/(1+h)$, hence $\|w\|_\infty\le Ca^2\log(2n)=o(1)$. We also need
\begin{equation}\label{eq:mixed-heat}
 \|w\|_{2,4}\le C\sqrt n\,a .
\end{equation}
\paragraph{A one-dimensional heat estimate.}
Suppress the axis index and let $B=(1-p)I+pT$, $D=T-I$, $\sigma^2=p(1-p)$. For $m=h+1$,
\[
 m\sigma^2|DB^h v|^2\le B^m(v^2)-(B^m v)^2.
\]
Indeed telescope the variance using $B(v^2)-(Bv)^2=\sigma^2(Dv)^2$. Each of the $m$ terms dominates $\sigma^2(DB^h v)^2$ by Jensen and commutation. This proves the sup norm bound. Squaring and applying Jensen again bounds $m^2\sigma^4|DB^h v|^4$ by $B^m(v^4)$.

At output site $z$ take $v(y)=u_t(y)-u_t(z-\lfloor mp\rfloor)$. This constant shift leaves the derivative unchanged. Sum over $t,z$ and apply \eqref{eq:fourth-lag} at the random lag $Z-\lfloor mp\rfloor$ for $Z\sim{\rm Bin}(m,p)$. Its expected modulus is at most $1+\sqrt{m\sigma^2}$. Thus
\[
 \|DB^h u\|_{\ell^4(t,z)}\le C(na^3)^{1/4}m^{-3/8}.
\]
Without centering, summation gives the operator norm $Cm^{-1/2}$ on $\ell^4$. Splitting $h$ as evenly as possible and applying the two bounds in succession gives $C(na^3)^{1/4}m^{-7/8}$ for the second difference.
For $DB^h (u-S_bu)$ take twice the first-difference bound or telescope at most $b$ second differences. The two bounds, after division by $(na^3)^{1/4}$, are $C(1+h)^{-3/8}$ and $Cb(1+h)^{-7/8}$. Apply the smaller bound in each coordinate. Factoring the product at each lag in the recursion for $w$ and extending the finite lag sum gives
\[
 \|w\|_{2,4}\le C(na^3)^{1/2}
 \sum_{h\ge0}\min\{(1+h)^{-3/4},b^2(1+h)^{-7/4}\}.
\]
Splitting at $h+1=b^2$ gives $O(\sqrt b)$ for the sum, proving \eqref{eq:mixed-heat}. Equivalently the summand is at most $\Phi((h+1)^{1/4})-\Phi(h^{1/4})$ for $\Phi(x)=16\sqrt b\,x/(\sqrt b+x)$. Indeed $x=(h+1)^{1/4}$ gives $x-h^{1/4}\ge1/(4x^3)$, and the difference is at least $4b/(x^3(\sqrt b+x)^2)$. This gives the uniform bound $16\sqrt b$ without a logarithmic loss.

Finally put $m_t=1+w_t$ and define the rows by
\[
 m_t(z)Q_t(z,z')=K_t(z,z')+w_t(z)K^0(z,z')+H_t(z,z').
\]
The row and incoming sums are $m_t$ and $m_{t+1}$, respectively. The weights sum to $N$, and the pointwise bounds ensure positivity and uniform lower bounds on the four edges. Since $|K_t-K^0|\le 2a$, each edge difference $K_t-Q_t$ has mixed norm at most $C(a\|w\|_{2,4}+\|H\|_{2,4})\le C\sqrt n\,a^2$. Writing $E_{\nu,t}$ for this difference on move $\nu$, the spatial triangle inequality now gives
\[
 \sum_t J_t=\sum_t\Big\|\sum_\nu |E_{\nu,t}|^2\Big\|_{\ell^2}
 \le\sum_\nu\sum_t\|E_{\nu,t}\|_{\ell^4}^2=\sum_\nu\|E_\nu\|_{2,4}^2\le Cna^4 .
\]
The logarithm in the pointwise estimate was used only to ensure positivity.
\end{proof}

\subsection{Two Estimates for Spatial Variation}
Put $\psi(r)=\min(r^2,|r|)$ and
$\mathcal D(g)=\sum_{z,i=1,2}\psi(g(z+e_i)-g(z))$.
Use $\langle\cdot\rangle$ for the uniform site average. For the forward estimate we only need $v\ge0$, $\langle v\rangle\le2$ and $\mathcal D(v)\le B_0$. Then
\begin{equation}\label{eq:eighth-huber}
 \langle e^{2v}\rangle\le e^8+2\exp(10+16e^3B_0).
\end{equation}
Indeed let $S_i=\{v>4+i\}$ and $v_i=\clip(v-4-i,0,1)$ for integers $i\ge0$. Each $S_i$ occupies at most half the grid. Write $E_i$ for the sum of squared edge differences of $v_i$. On each edge these differences have modulus at most one and their moduli sum to at most the original difference in modulus. Thus $\sum_i E_i\le\mathcal D(v)$. The row and column estimate below applies to every nonnegative array. For support at most $N/2$, absorbing the mean gives the counting-norm constant $1/[2(1-1/\sqrt2)]<2$. Thus $\|v_i\|_{\ell^2}\le2\sum_{\rm edges}|\Delta v_i|$. At most $4|S_i|$ edges contribute, so
\[
 |S_{i+1}|\le16|S_i|E_i\le |S_i|\exp(16e^3E_i-3).
\]
Here we used $x\le e^x$ at $x=16e^3E_i$. Iteration gives $|S_i|/N\le\exp(16e^3B_0-3i)$. On $S_i\setminus S_{i+1}$ we have $e^{2v}\le e^{10+2i}$. Summing this geometric bound proves \eqref{eq:eighth-huber}.

The backward estimate exploits the bounded terminal cost. Suppose $0\le Z\le M_*k$, with $Z=0$ on at least half the sites, $\mathcal S=\mathcal D(Z)/k^2\le B_1$, and $1\le k\le n^{1/8}$. For each fixed $M_*,B_1$, at all sufficiently large $n$,
\begin{equation}\label{eq:regularrough}
 \|Z/k\|_{L^{12}}\le C\sqrt{\mathcal S}
\end{equation}
with $C$ independent of $M_*,B_1$. For $P\ge\sqrt n$, one may take $C=144$ once $n\ge M_*^{40} B_1^8$. This is a sufficient threshold for this spatial inequality alone. To see the normalization, let $v=(Z/k)^6$. Its value at a site is bounded by its row mean plus the total variation along that row, and likewise for the column. Multiply the two bounds, average over all sites and take a square root. The arithmetic--geometric mean inequality gives
\[
 \|v\|_{L^2}\le \langle v\rangle+(2P)^{-1}\sum_{\rm edges}|\Delta v|,
 \qquad \langle v\rangle\le\|v\|_{L^2}/\sqrt2 .
\]
For $f=Z/k$ use $|\Delta v|\le6(f(z)^5+f(z')^5)|\Delta f|$ on edge $zz'$. H\"older with exponents $12/5$ and $q_*=12/7$, followed by division by $\|f\|_{L^{12}}^5$ when nonzero, gives
\[
 \|f\|_{L^{12}}^{q_*}\le C P^{q_*-2}\sum_{\rm edges}|\Delta f|^{q_*}
 \le C'\big(\mathcal S^{q_*/2}+M_*^{q_*-1} k P^{-2/7}\mathcal S\big).
\]
For $|\Delta Z|\le1$ use the squared gradient sum and H\"older. Elsewhere $|\Delta f|\le M_*$ and the absolute differences of $f$ sum to at most $k\mathcal S$. Since $kP^{-2/7}=O(n^{-1/56})$, the second term is eventually bounded by the first, uniformly for $\mathcal S\le B_1$.

\subsection{Escape Starting from Any One Point}
Here is the comparison we need. The exceptional sites of the transition estimates may move arbitrarily with time.

\begin{lemma}[Exit from moving sets]\label{lem:escapelevel}
On a two-dimensional torus with $N=P^2\asymp n$ sites let $K_t,Q_t$ have the four increments $\{0,1\}^2$ with probabilities bounded away from zero. Assume $m_tQ_t=m_{t+1}$ with $\sum m_t=N$ and $1/2\le m_t\le3/2$. Define $J_t$ as in Lemma~\ref{lem:mixed-cost}. For each cost constant $C$, there is $k_0$ depending only on $C$, the bounds on $N/n$ and the uniform probability and density bounds such that the following holds. Suppose $k_0\le k\le n^{1/8}$ and $\sum_{n\le t<2n}J_t\le C P k^2$. If $S_t$ are any deterministic sets of at most $N/2$ sites, then from any initial law at date $n$ the $K$ chain has probability at least $e^{-C'k}$ of leaving $S_t$ at some date $n\le t\le 2n$. This holds for all sufficiently large $n$, with $C^{\prime}$ depending only on the stated bounds.
\end{lemma}
\begin{proof}
\emph{Structure.} A forward estimate controls the law $\mu_s$ of the chain at one date $s$. A backward estimate shows that the value $w_s$ of an exit game is at most a fixed multiple of $k$ outside a set containing a fraction $O(k^{-9})$ of the sites. Combining the two at $s$ gives the bound. The constants are chosen in this order: $\delta$ and $c$ from the probability bounds; the forward constant in \eqref{eq:smallforward}; then $A$, $B_1$ and $\Upsilon$ in the level induction, all independent of $M_*$; then $M_*>r_*+2$; then $k_0$; finally $n$ large, where the only lower bound on $n$ that depends on $M_*$ is the one in \eqref{eq:regularrough}. The resulting $C'$ depends only on $r_*$.

Let $\langle f\rangle=N^{-1}\sum_z f(z)$ and $[f]_t=\langle m_t f\rangle$. We use one local inequality in both time directions. Let $\pi_i,u_i\ge\delta>0$ on four sites with $\sum_i\pi_i=1$. The $u_i$ need not sum to one. For $b=\log\sum_i u_i e^{z_i}$ and any two sites $i,j$,
\[
 b\ge\sum_l\pi_l z_l +\sum_l(u_l-\pi_l)
       +\frac{\delta}{32}\psi(z_i-z_j)-\frac{2}{\delta}\sum_l(u_l-\pi_l)^2 .
\]
Indeed for scalars $u,r>0$,
$u e^x\ge r(1+x-\log(r/u))\ge u+rx-(r-u)^2/u$.
Take $r=\pi+(\delta/4)v$ with $v=\clip(x,-1,1)$. Then $v^2\le vx=\psi(x)$, so
\[
 u e^x \ge u+\pi x+(\delta/8)\psi(x)-(2/\delta)(u-\pi)^2 .
\]
Apply this at $x_l=z_l-b$ and sum. The left side sums to one and
$\psi(z_i-z_j)\le4\max\{\psi(x_i),\psi(x_j)\}$.
In each group of four we average the bounds for the horizontal and vertical neighbors of the origin of the group. Summing over all group origins counts each directional difference once, for both predecessor and successor groups.

\paragraph{The distribution at intermediate dates.}
Let $\mu_{t+1}=\mu_t K_t$ from the given opening, with no killing. Set
\[
 \lambda_0=P/k^2,\qquad v_t=\log(1+\lambda_0^2\mu_t/m_t),\qquad
 \rho_i=1-e^{-v_t(i)}.
\]
Write $b_{ij}=K_t(i,j)/Q_t(i,j)-1$ on edges. The weights $\pi_{ji}=m_t(i)Q_t(i,j)/m_{t+1}(j)$ on predecessors sum to one. They give
\[
 v_{t+1}(j)=\log\sum_i\pi_{ji}
 (1+\rho_i b_{ij}) e^{v_t(i)}.
\]
Use $u_i=\pi_{ji}(1+\rho_i b_{ij})$, uniformly positive since $0\le\rho_i\le1$ and $K_t/Q_t$ is bounded below on edges. Sum with weights $m_{t+1}(j)$. The linear defects cancel since $\rho_i$ is constant along a row and $\sum_jQ_t(i,j)b_{ij}=0$. Retaining $\rho_i^2$ in the remaining terms gives
\[
 N([v_{t+1}]_{t+1}-[v_t]_t)
 \ge c\mathcal D(v_t)-C\sum_i\rho_i^2 j_t(i)
 \ge c\mathcal D(v_t)-C\lambda_0 J_t .
\]
Indeed $\sum_i\rho_i^4\le 2\lambda_0^2$ since $0\le\rho_i\le\min(1,2\lambda_0^2\mu_t(i))$. As $N[v_t]_t\le \lambda_0^2$,
\begin{equation}\label{eq:smallforward}
 \sum_{t=n}^{2n-1}\mathcal D(v_t)\le C(\lambda_0^2+\lambda_0Pk^2)\le Cn .
\end{equation}
At $\mathcal D(v_s)\le C$, we have $\langle v_s\rangle\le2\lambda_0^2/N\le2$. Since $N\mu_s=m_s k^4(e^{v_s}-1)$, \eqref{eq:eighth-huber} gives $\|N\mu_s\|_{L^2}\le C k^4$.

\paragraph{How unlikely is exit?}
Fix a large constant $M_*$ to be chosen last. Let $e^{-w_t(z)}$ be the expected value from $(t,z)$ of a payoff of one on exit during $[t,2n]$ and $e^{-M_*k}$ otherwise. Thus $w_t=0$ outside $S_t$, $w_{2n}=M_*k$ inside $S_{2n}$, and on $S_t$ at earlier dates $w_t=-\log K_t e^{-w_{t+1}}$. This use of $w$ is separate from the transport recursion.
For each $r\ge0$ define
\[
 Z_t^r=(w_t-kr)_+,\qquad V_t(r)=\langle\mathbf1_{\{w_t>kr\}}\rangle .
\]
Since $e^{-Z_t^r}=\min(1,e^{kr}e^{-w_t})$, concavity of truncation gives $e^{-Z_t^r}\ge K_t e^{-Z_{t+1}^r}$, including at sites already outside. Use the local inequality with $\pi_j=Q_t(i,j)$, $u_j=K_t(i,j)$ and $z_j=-Z_{t+1}^r(j)$. Multiply by $m_t(i)$ and use $m_t Q_t=m_{t+1}$ to obtain
\begin{equation}\label{eq:level-ineq}
 N[Z_t^r]_t+c\mathcal D(Z_{t+1}^r)
 \le N[Z_{t+1}^r]_{t+1}+CP J_t\sqrt{V_{t+1}(r)} .
\end{equation}
To see the volume factor, omit rows where all four successors have $Z_{t+1}^r=0$. There the left value and all differences vanish. In each remaining row the linear term still cancels and the error is at most $Cj_t(i)$. At most $4N V_{t+1}(r)$ rows remain. Cauchy--Schwarz gives the stated cost. This localization is why we needed a spatial $\ell^2$ bound on the squared errors.

\paragraph{One common date.}
Sum \eqref{eq:level-ineq} at $r=0$ to get
$\sum_t\mathcal D(w_{t+1})\le C(NM_*k+P^2k^2)\le C'nk^2$ for $k\ge M_*$, with $C'$ independent of $M_*$. We can select $s\in[n,4n/3]$ with $\mathcal D(v_s)\le C$ and
\begin{equation}\label{eq:max-good}
 \sum_{t=s}^{s+h-1}\big(\mathcal D(w_{t+1})+P J_t\big)\le C h k^2
 \qquad(1\le h\le 2n-s).
\end{equation}
To select $s$, combine the two costs
\[
 U_t=\mathcal D(v_t)+k^{-2}\big(\mathcal D(w_{t+1})+P J_t\big).
\]
The bounds above and \eqref{eq:smallforward} give $\sum_{t=n}^{2n-1}U_t<Cn/3$ for a sufficiently large $C$ independent of $M_*$. Maximize $\sum_{t=n}^{s-1}(U_t-C)$ over $n\le s\le 2n$. The maximum is nonnegative, so $s-n<n/3$. Comparing with $s+h$ gives $\sum_{t=s}^{s+h-1}U_t\le Ch$ for every admissible $h$. Taking $h=1$ controls the forward energy as well. The date depends on the opening law but not on a sampled trajectory.

\paragraph{Successively higher levels on shorter intervals.}
Put $\bar h=\lfloor n/k\rfloor$. Since $k\ge3$ and $s-n<n/3$, we have $s+2\bar h\le2n$. Set $\omega=2^{-1/8}$, $u_i=\omega^i$ and $h_i=\lfloor \bar h u_i^8\rfloor$. Stop at the first $I$ with $u_I^8\le k^{-6}$. Even $h_I$ diverges, since $u_I^8> k^{-6}/2$ and $n/k^7\ge n^{1/8}$. Start with $r_0=0$ and set $r_{i+1}=r_i+\Upsilon u_i$ for a fixed large $\Upsilon$. Define
\[
 Y_i=\max\left\{\max_{s\le t\le s+h_i}[Z_t^{r_i}/k]_t,
      \frac1{\bar h}\sum_{s<t\le s+h_i}\mathcal D(Z_t^{r_i})/k^2\right\}.
\]
For any $\tau\in[s+h_i,s+2\bar h]$, summing \eqref{eq:level-ineq} from each date to $\tau$ gives
\begin{equation}\label{eq:level-chain}
 Y_i\le C\left([Z_\tau^{r_i}/k]_\tau+
 \frac{1}{Pk}\sum_{t=s}^{\tau-1}J_t\sqrt{V_{t+1}(r_i)}\right),
\end{equation}
since $\bar hk\asymp N$. Indeed, starting at a maximizer bounds the first term of $Y_i$ by the terminal mass and accumulated cost. Starting at $s$ and discarding the initial mass bounds the second term by the same quantities up to a constant. In particular $Y_0\le A$ for a fixed $A$: take $s+\bar h<\tau\le s+2\bar h$ with $\mathcal D(w_\tau)/k^2\le C$ by \eqref{eq:max-good}, use \eqref{eq:regularrough} to bound the mean since $w_\tau$ vanishes off $S_\tau$, and apply \eqref{eq:max-good} to the sum.

We claim $Y_i\le A u_i^{12}$ through $I$. Fix $i<I$ and write $u=u_i$. Choose $s+h_{i+1}<\tau\le s+h_i$ with
\[
 \mathcal S=\mathcal D(Z_\tau^{r_i})/k^2\le C Y_i/u^8 .
\]
This is possible because the number of choices is at least $\bar h u^8/3$. By induction $\mathcal S\le CAu^4$. Apply \eqref{eq:regularrough} with $B_1$ large enough to cover both this bound and the initial estimate for $Y_0$. For $x=Z_\tau^{r_i}/k$ we have $(x-\Upsilon u)_+\le x^{12}/(\Upsilon u)^{11}$, hence
\[
 [Z_\tau^{r_{i+1}}/k]_\tau\le C \mathcal S^6/(\Upsilon u)^{11}\le C'(A)\Upsilon^{-11}u^{13}.
\]
Also $V_t(r_{i+1})\le2Y_i/(\Upsilon u)\le(2A/\Upsilon)u^{11}$ for $s\le t\le s+h_i$ by Markov's inequality. By \eqref{eq:max-good}, $\sum_{t=s}^{\tau-1}J_t/(Pk)\le Ch_i k/P^2\le Cu^8$. Use \eqref{eq:level-chain} at level $i+1$ with this $\tau$ to obtain
\begin{equation}\label{eq:level-step}
 Y_{i+1}\le C''(A)\left(\Upsilon^{-11}u^{13}+\Upsilon^{-1/2}u^{27/2}\right).
\end{equation}
Both powers exceed twelve. Choose $\Upsilon$ large enough that the sum of coefficients is at most $A\omega^{12}$. This closes the induction. The order of choices matters. First fix $A$, then $B_1,\Upsilon$, independently of $M_*$. Only the minimum $n$ in \eqref{eq:regularrough} needs to wait for $M_*$.

\paragraph{Removing the terminal floor.}
Write $r_* = \Upsilon/(1-\omega)+1$. At date $s$ the fraction of sites with $w_s>k r_*$ is at most $2Y_I\le 2A k^{-9}$. Its $\mu_s$ probability is at most $Ck^4 k^{-9/2}\le1/2$ by Cauchy--Schwarz once $k_0$ is large enough. Put $\phi_t=e^{-w_t}$ and let $\alpha$ be the probability of exit. Since $\phi_t\ge K_t \phi_{t+1}$ and $\mu_{t+1}=\mu_tK_t$ for the full chain, including paths that already exited,
\[
 \alpha+(1-\alpha)e^{-M_*k}=\mu_n \phi_n\ge\mu_s \phi_s
 \ge \tfrac12 e^{-kr_*}.
\]
Choose $M_*>r_*+2$, then $k_0\ge\max(M_*,3)$ sufficiently large, then $n$ sufficiently large. Subtracting the terminal floor proves the uniform bound.
\end{proof}

\subsection{From Exit to Actual Declarations}\label{app:exit}
\begin{proof}[Conclusion of the proof of Theorem~\ref{th:universal-eighth}]
For $n\le t\le 2n$ project the integer square of radius $\lceil B\sqrt n+1\rceil$ about $(\lfloor tp\rfloor,\lfloor tq\rfloor)$ onto the torus. It contains the projection of every pair with $\max(|X-tp|,|Y-tq|)\le B\sqrt n$. Each occupies at most half the sites. Lemmas~\ref{lem:mixed-cost} and~\ref{lem:escapelevel} imply exit from these moving sets with probability at least $e^{-C_5 k}$ from any opening residue.

On $\{W_n\le16\sqrt n\}$ write $w=W_t-W_n$ on the raw history tree. If $w<\sqrt n$ then \eqref{eq:eighth-wealth} puts the raw state inside the square since $\gamma B=2\sqrt2 C+17$. The projection is inside too. If also $d_t\le a$, both counts are in their chosen intervals and clipping leaves both probabilities unchanged. This observation lets us compare the exit and violation probabilities directly, before taking any future draws.

Let $U$ be the probability under the capped kernel of a projected exit from the current date through $2n$, and $V$ the actual probability of a violation $d_t>a$ from the current date through $2n-1$. At any raw history with $h$ draws remaining and for every $\lambda\ge0$,
\[
 U\le V+\exp\{\lambda(w-\sqrt n)+h\lambda^2a^2/4\}.
\]
If $w\ge\sqrt n$, the exponential is at least one. Otherwise the state is inside. At $h=0$ both probabilities vanish, and at a current violation with $h>0$ we have $V=1$. In the remaining case put $x=F_t(Y_t)$, $y=G_t(X_t)$. Both recursions use the same four transitions. Conditional on the raw history,
\[
 \Delta W=(x-p)(J-y)-(y-q)(I-x),\qquad
 \E[e^{\lambda\Delta W}\mid\mathcal F_t]
 \le e^{\lambda^2((x-p)^2+(y-q)^2)/8}\le e^{\lambda^2a^2/4}.
\]
The first bound uses independence of the two current actions and Hoeffding's lemma for each centered bit. Averaging the comparison for the four children proves it by backward induction. Note that the terminal draw can cause an exit even though no declaration at $2n$ is tested. With $w=0$, $h=n$ and $\lambda=2/(\sqrt n\,a^2)$, we get
\begin{equation}\label{eq:eighth-hazard}
 \Prb\{\max_{n\le t<2n}d_t>a\mid\mathcal F_n\}
 \ge e^{-C_5 n^{1/4}a^2}-e^{-1/a^2}
 \quad\text{on }\{W_n\le16\sqrt n\}.
\end{equation}
The comparison never conditions on a future localization event.

Choose $0<c_0\le1$ with $(C_5+1)c_0^2\le1$. Uniformly for $k_0\le k\le c_0 n^{1/8}$ we have $1/a^2=n^{1/4}/k\ge(C_5+1)k$. Thus the conditional lower bound is at least $\tfrac12 e^{-C_5 k}$.

Fix the period multiplier $L_0$ and the weak bound for aperture $L_0+2$ before choosing $C_5$. For $n=2^j$ take $k=c_*^2\log(j+2)$ with $c_*=(2C_5)^{-1/2}$. Then $k\to\infty$, $k=o(n^{1/8})$ and $a^2\log n=o(1)$. In Lemma~\ref{lem:repeated} use $b_j=n$, the event of a violation and weight $1/(2\sqrt{j+2})$. On any sufficiently late tail the sum of the weights diverges, so the probability of no violation on that tail is zero. Take a countable union over tails. At each late violation, $t\ge n$ and $0<\log\log t\le\log(j+2)$, giving the asserted limsup.
\end{proof}

\begin{corollary}[Frequency on a prescribed sequence]\label{cor:density}
Under the same hypotheses fix any strictly increasing deterministic sequence $j_i$ of dyad indices. Write $n_i=2^{j_i}$ and $B_i=n_i^{1/8}\max_{n_i\le t<2n_i}d_t$. For each fixed $A\ge\sqrt{k_0}$,
\[
 \liminf_{m\to\infty}\frac1m\#\{i\le m:B_i>A\}\ge e^{-C_5 A^2}/64\qquad\text{almost surely}.
\]
For every $0<\xi<1$ there is $c_\xi>0$ such that among the first $m$ selected blocks at least order $m^{1-\xi}$ have $B_i>c_\xi\sqrt{\log(i+2)}$, almost surely for all large $m$.
\end{corollary}
\begin{proof}
Take $k=A^2$ or $k=c_\xi^2\log(i+2)$ with $C_5c_\xi^2<\xi$. In each case all sufficiently late selected indices are in the uniform range. Give each such index weight $\tfrac12 e^{-C_5k}$ and take both the event empty and the weight zero on all remaining dyads. Apply Lemma~\ref{lem:repeated} through $j_m$. The total weight $V$ is eventually at least a constant times $m^{1-\xi}$, so $2e^{-V/32}$ is summable in $m$. Borel--Cantelli proves both assertions. The full-measure event can depend on the prescribed sequence.
\end{proof}

\begin{corollary}[Joint confidence on finitely many blocks]\label{cor:firstbreach}
Select any finite set of sufficiently late dyads in advance. For each selected $j$, put $n=2^j$ and fix a threshold $a_j$ with $k_0\le k_j=n^{1/4}a_j^2\le c_0 n^{1/8}$. If with probability at least $1-\delta$, $0<\delta\le1/4$, all selected maxima are at most their thresholds, then
\[
 \sum_{j\ \mathrm{selected}}e^{-C_5 k_j}\le4\delta .
\]
In particular, for $m$ selected dyads at a common normalized threshold $a_j=A n^{-1/8}$ in this range, $A^2\ge C_5^{-1}\log(m/(4\delta))$.
\end{corollary}
\begin{proof}
Write $G_j=\{W_n\le16\sqrt n\}$. At late dates $\Prb(G_j)\ge3/4$, since $|W_s|\le\sqrt n$ at the prescribed starting date $s$ and subsequent martingale increments have modulus at most two. Indeed their sum has second moment at most $4n$. Let $D_j$ be the event of no earlier selected violation. It is known at the opening and $\Prb(D_j\cap G_j)\ge3/4-\delta\ge1/2$. Integrating the conditional bound after \eqref{eq:eighth-hazard} on $D_j$ gives first violation on block $j$ with probability at least $e^{-C_5 k_j}/4$. These events are disjoint. Sum their probabilities.
\end{proof}

\begin{corollary}[Selection from past play]\label{cor:adaptive}
At each dyad opening $n=2^j$ an observer may make an $\mathcal F_n$-measurable decision whether to select $[n,2n)$. For each selected dyad, write $B_i=n^{1/8}\max_{n\le t<2n}d_t$, where $i$ counts selections. For a prescribed prefix ending at $s$ put $\Sigma_n=\sum_{s\le t<n}d_t^2$. Under the hypotheses of Theorem~\ref{th:universal-eighth}, fix any such selection rule. Almost surely, on paths with infinitely many selections and $\Sigma_n\le16n/\log(j+2)$ at all sufficiently late selected openings,
\[
 \limsup_{i\to\infty}\frac{B_i}{\sqrt{\log(i+2)}}\ge 1/\sqrt{C_5}.
\]
For each fixed $A\ge\sqrt{k_0}$ the lower frequency of $B_i>A$ among selections is at least $e^{-C_5 A^2}/2$ on these paths.
\end{corollary}
Here $C_5,k_0$ are the constants of the block estimate \eqref{eq:eighth-hazard}, valid for $k_0\le k\le c_0n^{1/8}$. Any polynomial decay suffices. The null set may depend on the rule. Unlike Corollaries~\ref{cor:density} and~\ref{cor:jointvariation}, the selected blocks may depend on the past, so the weights below are predictable rather than deterministic.

\begin{proof}
The conditional moment bound preceding \eqref{eq:eighth-hazard} gives $\E\exp\{\lambda(W_n-W_s)-\lambda^2 \Sigma_n/4\}\le1$. For $|W_s|\le\sqrt n$ take $\lambda=\log(j+2)/\sqrt n$. On $W_n>16\sqrt n$ and $\Sigma_n\le16n/\log(j+2)$ the exponent exceeds $11\log(j+2)$. The joint probabilities are summable over all dyads. Hence all sufficiently late selected openings on the stated paths have $W_n\le16\sqrt n$.

The block estimate holds at each eligible history, so the test threshold may depend on that history. At selected openings choose $k_i=A^2$ or $k_i=C_5^{-1}\log(i+2)$. Count a hit when $B_i>\sqrt{k_i}$. Credit the test $w_j=e^{-C_5k_i}/2$ if $W_n\le16\sqrt n$ and the block estimate applies, and zero otherwise. On other dyads both credit and hit are zero. The conditional hit probability is at least $w_j$. The range restrictions eventually hold because the selection index cannot exceed $j+1$.

Through any number of dyads let $\mathcal C$ be the total credit and $\mathcal N$ the hit count. For $\eta>0$ the process $\exp\big((1-e^{-\eta})\mathcal C-\eta \mathcal N\big)$ is a nonnegative supermartingale starting at one. The weight $w_j$ is known at the start of block $j$. With conditional hit probability $p_j$, the expected multiplier is $e^{(1-e^{-\eta})w_j}[1-(1-e^{-\eta})p_j]\le1$. Its running supremum is finite almost surely by the maximal inequality. Taking rational $\eta\downarrow0$ gives $\liminf \mathcal N/\mathcal C\ge1$ wherever $\mathcal C\to\infty$. The two choices give linear and harmonic growth of credit, respectively. No probability is conditioned on future decay.
\end{proof}

\begin{corollary}[Simultaneous variation]\label{cor:jointvariation}
Under Theorem~\ref{th:universal-eighth}, fix $n=2^j$ and use the $m=\lceil L_0\sqrt n\rceil$ consecutive central counts starting at $\lfloor\theta t\rfloor-\lfloor m/2\rfloor$ ($\theta=q,p$) with $L_0=16(B+4)$ for each table. Set $b_t$ to the smaller of the two values $(m^{-1}\sum|\Delta F_t|^4)^{1/4}$ and $(m^{-1}\sum|\Delta G_t|^4)^{1/4}$ over internal adjacent pairs. Put $\mathcal V_j=\sum_{n\le t<2n}b_t^2$. On any fixed infinite subsequence of dyads, almost surely a positive lower fraction satisfy
\[
 \sqrt{1+\mathcal V_j}\max_{n\le t<2n}d_t>c
\]
for a constant $c>0$ depending only on $p,q,C$. Thus almost-sure convergence requires $\mathcal V_j\to\infty$.
\end{corollary}
\begin{proof}
Clip at $a=c/\sqrt{1+\mathcal V_j}$. Append each clipped deviation list in reverse to itself, giving period $P=2m$. Anchor the first copy at the original count residues modulo $2m$ at each date. Both seams have zero jump. If $G_t$ attains the minimum, $\sum_x|D_xg|^4\le P b_t^4$ by clipping and reflection. Then change the probabilities on edges $01,00$ by $-fD_xg,+fD_xg$, respectively. Otherwise use $10,00$ and $-gD_yf,+gD_yf$. This cancels $D_xD_y(fg)$ exactly, so $Q_t$ preserves unit mass. Each change is at most $2a^2$, so for $c\le\gamma/8$ all probabilities exceed $\gamma^2/2$. In the first case $J_t^2=4\sum_y f(y)^4\sum_x|D_xg|^4\le4P^2a^4 b_t^4$, and symmetrically in the second. Thus $\sum_t J_t\le2Pa^2\mathcal V_j\le2P$. Lemma~\ref{lem:escapelevel} with cost constant two and fixed $k=k_0$ (independent of the clipping level here) gives exit probability $\rho>0$ independent of $c$. The backward comparison preceding \eqref{eq:eighth-hazard} loses at most $e^{-1/c^2}$. Here we apply the backward induction with this new $a$ directly, without setting $k=n^{1/4}a^2$. Choose $c$ so this loss is below $\rho/2$. Apply Lemma~\ref{lem:repeated} with weight $\rho/2$ on the selected blocks and zero elsewhere, then Borel--Cantelli as in Corollary~\ref{cor:density}. The sequence $\mathcal V_j$ is deterministic: it is determined by the tables. If it fails to diverge, choose a deterministic subsequence along which it is bounded.
\end{proof}